\documentclass[10pt,twocolumn,letterpaper]{article}

\usepackage{cvpr}              
\definecolor{cvprblue}{rgb}{0.21,0.49,0.74}
\usepackage[pagebackref,breaklinks,colorlinks,allcolors=cvprblue]{hyperref}
\usepackage{overpic}
\usepackage{multirow}
\usepackage{makecell}
\def\confName{CVPR}
\def\confYear{2027}

\usepackage{colortbl}
\usepackage{amsthm}
\definecolor{histreal}{HTML}{FF7F0E}
\definecolor{histsynthetic}{HTML}{1F77B4}
\newtheorem{proposition}{Proposition}
\definecolor{rankfirst}{RGB}{110,163,211}   
\definecolor{ranksecond}{RGB}{163,198,230}  
\definecolor{rankthird}{RGB}{210,228,244}   

\providecommand{\first}[1]{}
\providecommand{\second}[1]{}
\providecommand{\third}[1]{}

\renewcommand{\first}[1]{\cellcolor{rankfirst}#1}
\renewcommand{\second}[1]{\cellcolor{ranksecond}#1}
\renewcommand{\third}[1]{\cellcolor{rankthird}#1}

\title{RAPID: Efficient RAW Noise Synthesis via Physics-Initialized Dynamics for Low-Light Denoising}

\author{
Kaifeng Pang$^{1}$\thanks{This work was conducted during an internship at Samsung Research America.}
\quad
Soumendu Majee$^{2}$
\quad
Seok-Jun Lee$^{2}$
\quad
Hamid Rahim Sheikh$^{2}$\\
$^{1}$University of California, Los Angeles
\qquad
$^{2}$Samsung Research America\\
{\tt\small kaifengpang@mednet.ucla.edu}
\quad
{\tt\small \{s.majee, seokjun1.lee, hr.sheikh\}@samsung.com}
}

\begin{document}
\maketitle
\begin{abstract}
Realistic noise synthesis enables scalable training of low-light RAW denoisers by 
generating training pairs from clean images, reducing the need for costly paired image 
acquisition.
However, conventional physics-based approaches may fail to capture complex sensor noise, while diffusion-based methods are computationally expensive when generating large synthetic datasets.
We propose \textbf{RAPID}, an efficient generative framework for \textbf{RA}W noise synthesis with \textbf{P}hysics-\textbf{I}nitialized \textbf{D}ynamics.
RAPID uses conditional flow matching to learn transport dynamics from a physics-based 
noise prior to the real sensor noise distribution.
Because the prior already captures the dominant noise statistics, the learned dynamics 
are easier to integrate, enabling high-quality synthesis with few sampling steps.
We further introduce a pseudo-online training strategy that progressively refreshes a synthetic data pool during denoiser training, increasing noise diversity at a 
manageable generation cost.
RAPID supports noise synthesis both with and without additional calibration frames.
Extensive experiments demonstrate high-fidelity noise synthesis and state-of-the-art 
denoising results, with a $33.5\times$ sampling speedup over the diffusion-based 
baseline.
RAPID also maintains strong performance with limited paired training data and supports 
adaptation to new sensors through few-shot fine-tuning.
\end{abstract}    
\section{Introduction}
\label{sec:intro}

\begin{figure}[t]
    \centering
    \includegraphics[width=\linewidth]{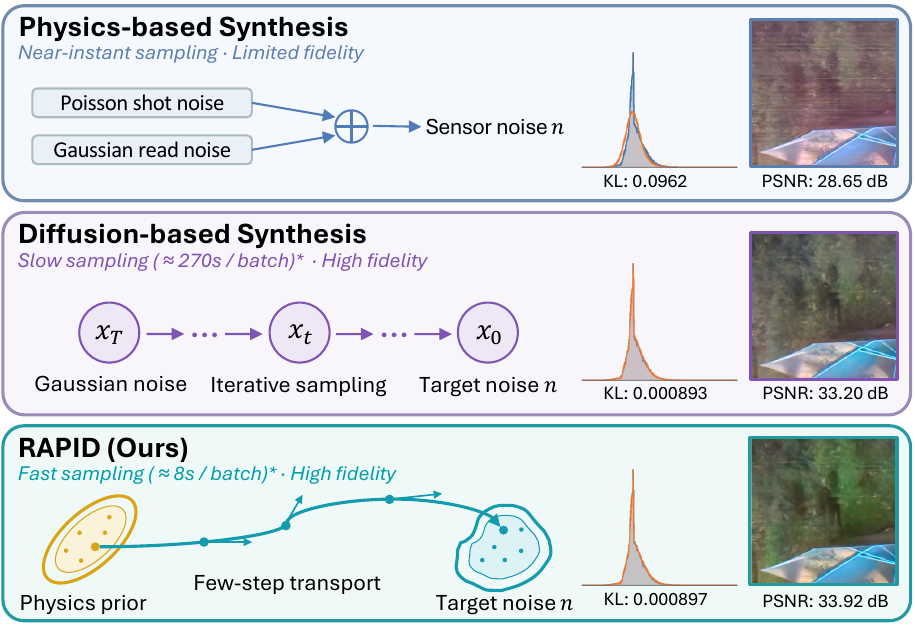}
    \par
    {\raggedright\scriptsize
    \noindent$^{*}$Sampling time per batch: 24 patches of size $512\times512$ on one H100 GPU.\par}
    \caption{\textbf{Comparison of noise synthesis paradigms.}
    \textbf{Top:} Physics-based methods combine predefined noise components.
    \textbf{Middle:} Diffusion-based methods iteratively generate noise from a Gaussian source.
    \textbf{Bottom:} RAPID learns transport dynamics from a physics-based prior through
    flow matching for high-fidelity, few-step synthesis.
    The physics-based and diffusion-based examples use PG~\cite{foi2008practical} 
    and NoiseDiff~\cite{lu2025dark}, respectively.
    Histograms compare real (\textcolor{histreal}{orange}) and synthetic
    (\textcolor{histsynthetic}{blue}) noise, with corresponding KL divergences.
    \textbf{Right:} SID denoising results at exposure ratio $\times300$,
    using denoisers trained on each method's synthetic data.
    Crops are shown with full-image RAW PSNR.}
    \label{fig:intro}
\end{figure}

Low-light photography with consumer cameras is challenging due to severe sensor 
noise, resulting in degraded image quality and loss of fine 
details~\cite{zhang2023towards}.
Deep learning-based denoising offers a promising approach to recovering
high-quality images from noisy 
observations~\cite{chen2018learning,liang2021swinir,mosleh2024non,Majee_2026_CVPR}.
However, supervised denoising training typically relies on large numbers 
of paired clean and noisy images.
Collecting well-aligned image pairs across diverse scenes and camera 
settings is time-consuming and labor-intensive, limiting the scalability
of this approach.
Noise synthesis offers an alternative by generating synthetic noisy images
from clean images using a noise model, thereby reducing the need for 
paired data collection.

Physics-based noise models characterize sensor noise through explicit statistical 
formulations of the image acquisition process~\cite{foi2008practical,wei2021physics,mosleh2024non,li2025noise,lu20262}.
%
For example, prior work ranges from Poisson--Gaussian (PG) modeling~\cite{foi2008practical} to finer-grained sensor-noise decomposition, as in ELD~\cite{wei2021physics}.
Although efficient to sample from, physics-based noise models may not fully capture 
complex sensor noise due to their predefined distributional assumptions, leading to a 
mismatch between synthetic and real noise that can compromise downstream denoising
performance~\cite{lu2025dark}.
Moreover, these models often rely on sensor-specific calibration using additional 
measurements, such as dark frames and flat-field images, introducing extra data 
acquisition and calibration effort when adapting to new sensors~\cite{wei2021physics,lu20262}.

With the development of deep learning, learning-based approaches
model sensor noise by learning its statistical characteristics from real 
data~\cite{abdelhamed2019noise}.
Generative models, including normalizing flows~\cite{abdelhamed2019noise}, 
generative adversarial networks (GANs)~\cite{zhang2023towards}, and 
diffusion models~\cite{lu2025dark}, have shown promising results in synthesizing 
realistic sensor noise.
However, normalizing flows have constraints on network architecture, while GANs can 
suffer from unstable training~\cite{lu2025dark}.
More recently, diffusion models have demonstrated effectiveness in 
capturing complex noise distributions, achieving state-of-the-art synthesis
performance~\cite{lu2025dark}.
Nevertheless, learning accurate noise distributions requires sufficient and diverse 
paired data, which can be costly to acquire.
Moreover, the iterative sampling of diffusion models makes large-scale 
noise synthesis computationally expensive.
These challenges motivate noise synthesis methods that are both data-efficient and 
computationally efficient.
Previous studies have explored informative start distributions for generative 
models~\cite{lee2021priorgrad,liu2023i2sb,tong2023improving}. 
%
Conditional flow matching~\cite{tong2023improving} provides a flexible framework 
for learning transport dynamics between general source and target distributions, 
offering a natural way to incorporate physics-based priors into noise synthesis.

In this paper, we propose \textbf{RAPID}, a few-step generative framework 
for \textbf{RA}W noise synthesis 
with \textbf{P}hysics-\textbf{I}nitialized \textbf{D}ynamics.
As illustrated in~\Cref{fig:intro}, RAPID formulates 
flow-matching~\cite{lipman2022flow} transport dynamics that transform a 
physics-based noise prior into the real sensor noise distribution.
Specifically, we initialize the generation trajectory with noise sampled from 
a simple physics-based model with pre-estimated parameters, allowing the model to 
focus on learning the remaining discrepancy between the physical approximation and 
real noise.
This simplified transport enables high-fidelity noise synthesis 
with far fewer sampling steps than diffusion-based approaches, while potentially 
reducing training data requirements.
We evaluate the utility of synthesized noise by training denoisers on synthetic 
clean--noisy pairs and testing them on real noisy images.
To increase noise diversity during denoiser training, we further introduce a 
pseudo-online strategy that progressively refreshes the synthetic training pool
with newly generated noise realizations.
%
Comprehensive experiments demonstrate that RAPID achieves state-of-the-art 
downstream denoising performance across multiple datasets and evaluation settings.
Compared with NoiseDiff, a state-of-the-art diffusion-based approach, RAPID 
generates sensor noise $33.5\times$ faster while maintaining comparable 
synthesis fidelity, making progressive data refresh practical during denoiser 
training.
RAPID supports noise synthesis with and without additional calibration frames 
and maintains strong performance with limited paired training data and few-shot 
cross-sensor adaptation.

Our contributions can be summarized as follows:
\begin{itemize}
\item We propose RAPID, a physics-initialized flow matching framework that learns transport dynamics from a physics-based noise prior to real sensor noise, enabling 
fast, few-step, high-fidelity RAW noise synthesis.
\item We introduce a pseudo-online denoiser training strategy that progressively 
refreshes a synthetic data pool, exposing the denoiser to diverse noise realizations.
\end{itemize}


\section{Related work}
\label{sec:related}

\paragraph{Physics-based noise synthesis.}
Classical noise modeling often adopts the additive white Gaussian noise (AWGN) 
model~\cite{dabov2007image,zhang2017beyond}, 
which neglects the signal-dependent nature of the sensor 
noise~\cite{plotz2017benchmarking,abdelhamed2018high}.
The Poisson--Gaussian (PG) model accounts for this dependency by combining
Poisson shot noise with Gaussian read 
noise~\cite{foi2008practical,foi2009clipped,bahler2022pogain,mosleh2026raw}, and can be
further approximated by the heteroscedastic Gaussian
model for sufficiently large photon counts~\cite{foi2008practical,mosleh2026raw}.
Wei et al.~\cite{wei2021physics} propose a more detailed noise decomposition
based on the image formation pipeline, using a Tukey--lambda
distribution for read noise and accounting for row noise, quantization noise,
and color bias.
PNNP~\cite{feng2026learning} models signal-independent noise through physics-based
calibration of band-wise and frame-wise noise, along with a neural proxy for
the pixel-wise component.

Beyond explicit parametric modeling, data augmentation strategies for noise
synthesis from available measurements have also been
explored~\cite{zhang2021rethinking,feng2023learnability,mosleh2024non,lu20262}.
Mosleh et al.~\cite{mosleh2024non} propose a non-parametric noise model which constructs
distributions at different intensity levels directly from captured images.
Zhang et al.~\cite{zhang2021rethinking} synthesize shot noise using the Poisson model
while directly sampling signal-independent noise from real dark frames.
Feng et al.~\cite{feng2023learnability} introduce shot noise augmentation
and dark shading correction to augment training data and simplify
the denoising training.
Lu et al.~\cite{lu20262} use phase randomization to augment
available dark frames for diverse signal-independent noise realizations.

Related efforts also seek to reduce calibration and adaptation costs~\cite{jin2023lighting,li2025noise}.
LED~\cite{jin2023lighting} proposes a fine-tuning strategy to adapt the 
denoiser to a target camera with a small number of paired images.
Li et al.~\cite{li2025noise} show that combining the estimated system gain for 
shot noise and dark-frame sampling can reduce calibration effort for noise 
synthesis.

Together, these previous works show that physics-based noise synthesis can capture 
key sensor noise statistics for downstream denoising.
However, these methods mostly rely on predefined distributional assumptions that
struggle to fully capture the complex and sensor-specific noise characteristics.
Moreover, adapting these approaches to new sensors often requires recalibration
and additional measurements, such as dedicated dark frames or flat-field images,
making cross-sensor adaptation costly.

\paragraph{Learning-based noise synthesis.}
Advances in generative
models~\cite{rezende2015variational,goodfellow2020generative,ho2020denoising,song2020denoising}
have motivated learning-based noise
synthesis~\cite{abdelhamed2019noise,monakhova2022dancing,cao2023physics,zhang2023towards,lu2025dark},
which learns noise distributions from real observations.
NoiseFlow~\cite{abdelhamed2019noise} uses conditional normalizing flows for RAW noise 
modeling.
Zhang et al.~\cite{zhang2023towards} combine a Poisson model for signal-dependent noise 
with a GAN-based generator for signal-independent noise.
Starlight~\cite{monakhova2022dancing} uses adversarial training to optimize
a physics-based noise model for imaging under extremely low light.
Cao et al.~\cite{cao2023physics} introduce a physics-guided, ISO-dependent
normalizing flow model that learns noise parameters, reducing the need for manual 
calibration.
These methods demonstrate the potential of learning-based RAW noise synthesis,
although normalizing flows impose architectural constraints and GANs can suffer
from training instability~\cite{lu2025dark}.
More recently, NoiseDiff~\cite{lu2025dark} applies diffusion models to
RAW noise synthesis, achieving state-of-the-art noise synthesis and downstream 
denoising performance.
However, generating sensor noise from Gaussian noise through many iterative
sampling steps brings substantial computational costs.
This overhead prolongs the synthetic dataset preparation, limiting the practicality of large-scale synthesis.

\paragraph{Informative priors and distribution transport.}
Informative priors and distribution transport have been explored to improve the 
efficiency and quality of generative modeling.
PriorGrad~\cite{lee2021priorgrad} uses a data-dependent Gaussian prior to improve 
conditional diffusion for speech synthesis.
I$^2$SB~\cite{liu2023i2sb} learns diffusion bridges from degraded to clean images, 
exploiting the structural information in degraded inputs to enable image restoration
with fewer sampling steps.
Conditional flow matching~\cite{tong2023improving} supports general source distributions, 
while its OT-CFM variant uses optimal transport couplings to simplify the learned 
dynamics and improve sampling efficiency.
Building on these ideas, RAPID uses a physics-based noise model as the source 
distribution and learns its transport dynamics to realistic RAW noise, 
enabling efficient few-step generation.
\section{Method}
\label{sec:method}

\subsection{Overview}
\label{subsec:overview}
Given paired clean and noisy observations, our goal is to learn a few-step
conditional noise generator that synthesizes realistic sensor noise for 
training low-light denoisers.
Our framework consists of two components: physics-initialized noise synthesis and pseudo-online denoiser training.
First, we estimate a physics-based noise prior and learn few-step flow-matching transport dynamics from this 
prior to the real noise distribution (\Cref{fig:rapid}).
Second, we use the trained generator as a data engine for pseudo-online denoiser training, where newly 
generated clean--noisy pairs progressively replace the oldest synthetic pairs  (\Cref{fig:online}).

\subsection{Physics-Initialized Flow Matching}
\label{subsec:pgfm}

\subsubsection{Conditional flow matching}
Given a clean RAW image \(x_{\text{clean}}\) and its noisy counterpart \(x_{\text{noisy}}\), we rescale 
the noisy image to the clean exposure level and calculate the sensor noise as
\begin{equation}
    n_1 = r x_{\text{noisy}} - x_{\text{clean}},
\end{equation}
where \(r\) denotes the exposure ratio between the clean and noisy images.
We formulate noise synthesis as conditional transport dynamics from a source distribution \(p_0(\cdot\mid c)\)
to the real noise distribution \(p_{\text{gt}}(\cdot\mid c)\), 
where $c$ is the condition that consists of the clean RAW image, ISO, exposure ratio, and spatial coordinates.
Given independently sampled \(n_0 \sim p_0(\cdot\mid c)\) and \(n_1 \sim p_{\text{gt}}(\cdot\mid c)\), 
we construct the linear interpolation path
\begin{equation}
    n_t = (1-t)n_0 + t n_1,
    \qquad t\sim\mathcal{U}(0,1),
    \label{eq:interpolation}
\end{equation}
with pathwise velocity \(u_t = \mathrm{d}n_t/\mathrm{d}t = n_1-n_0\).
We train a velocity field \(v_\theta(n_t,t;c)\) using the conditional flow matching (CFM) objective:
\begin{equation}
    \mathcal{L}_{\mathrm{FM}}
    =
    \mathbb{E}_{c,t,n_0,n_1}
    \left[
        \left\|
        v_\theta(n_t,t;c)-(n_1-n_0)
        \right\|_2^2
    \right].
    \label{eq:fm_loss}
\end{equation}
We parameterize $v_\theta$ using the same two-branch U-Net and MLP architecture as 
NoiseDiff~\cite{lu2025dark}.

\begin{figure}[!t]
    \centering
    \includegraphics[width=\linewidth]{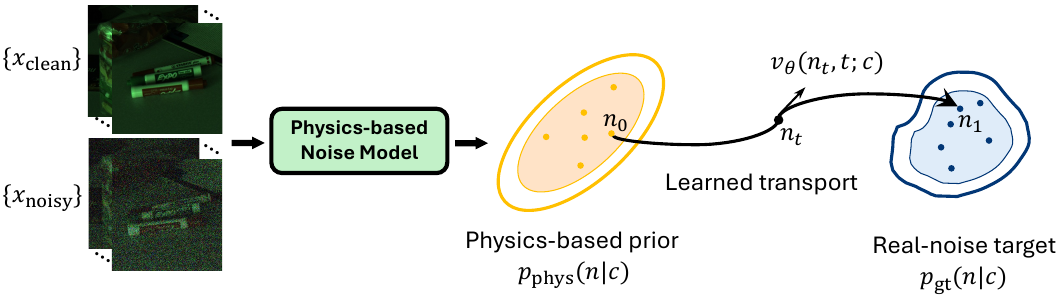}
    \caption{\textbf{Physics-initialized noise transport dynamics.}
    A physics-based noise model estimated from paired clean and noisy RAW observations 
    defines the prior $p_{\text{phys}}(n|c)$.
    RAPID learns flow-matching transport dynamics, parameterized by a
    conditional velocity field $v_{\theta}(n_t,t;c)$, to transform this prior
    into the real sensor noise distribution $p_{\text{gt}}(n|c)$,
    enabling few-step generation.
    }
    \label{fig:rapid}
\end{figure}

\subsubsection{Physics-initialized dynamics}

\paragraph{Theoretical motivation.}
A key flexibility of CFM is that the transport dynamics
can be built between general source and target distributions, without
requiring a standard Gaussian distribution~\cite{tong2023improving}.
We exploit this flexibility by setting
\(p_0(\cdot\mid c)=p_{\mathrm{phys}}(\cdot\mid c)\),
where \(p_{\mathrm{phys}}(\cdot\mid c)\) is a physics-based prior that captures 
dominant sensor-noise statistics (\Cref{fig:rapid}).
%
%
To investigate how source noise statistics affect finite-step sampling, 
we analyze a Gaussian surrogate under the independent coupling used in our CFM 
objective.

\begin{proposition}[\textbf{Variance alignment}]
\label{prop:variance_alignment}
For a fixed condition \(c\), let \(n_0\) and \(n_1\) be
conditionally independent Gaussian noise vectors with
\(n_k\mid c\sim\mathcal{N}(0,\Sigma_k)\), \(k\in\{0,1\}\), where
\(\Sigma_k=\operatorname{diag}(\sigma_{k,1}^2,\ldots,\sigma_{k,d}^2)\)
and \(\sigma_{k,i}>0\).
Under the linear interpolation path \(n_t=(1-t)n_0+tn_1\),
consider the population-optimal CFM velocity field
\[
v^*(n,t;c)
=
\mathbb{E}[n_1-n_0\mid n_t=n,t,c].
\]
Let \(\widehat{p}_{1,S}\) denote the distribution obtained
by integrating this field from \(t=0\) to \(t=1\) using
\(S\geq1\) uniform explicit Euler steps, initialized from
\(\mathcal{N}(0,\Sigma_0)\).
Then
\begin{equation}
\frac{
W_2\!\left(\widehat{p}_{1,S},\mathcal{N}(0,\Sigma_1)\right)
}{
\sqrt{\operatorname{tr}(\Sigma_1)}
}
\leq
\frac{1}{2S}
\left[
1+\frac{\pi}{4}
\max_i\left(\rho_i+\rho_i^{-1}\right)
\right],
\label{eq:variance_sampling_bound}
\end{equation}
where \(\rho_i=\sigma_{0,i}/\sigma_{1,i}\) and
\(W_2\) denotes the 2-Wasserstein distance.
For fixed \(\Sigma_1\) and \(S\), this upper bound is
minimized if and only if \(\Sigma_0=\Sigma_1\).
\footnote{The proof is provided in the supplementary material.}
\end{proposition}

Proposition~\ref{prop:variance_alignment} shows that matching source and target
variances minimizes an explicit upper bound on finite-step Euler sampling error 
under the Gaussian surrogate.
This motivates using a physics-based prior that approximates the variance of real 
sensor noise.

\paragraph{Physics-based initialization.}
We utilize the simple Poisson--Gaussian (PG) model as the physics-based prior,
although the proposed framework is not restricted to this specific noise model.
We estimate its parameters separately for each ISO using $K$
clean--noisy RAW pairs from the training set.
Specifically, we extract noise residuals from paired observations
and fit the relationship between clean intensity and noise variance
using intensity-binned patches~\cite{foi2008practical}.
This calibration can be completed within minutes, introducing negligible
computational overhead relative to the overall training process.

At inference, we sample \(n_0\sim p_{\mathrm{phys}}(\cdot\mid c)\)
from the PG model prior and generate sensor noise by integrating
the learned dynamics
\(\mathrm{d}n_t/\mathrm{d}t=v_\theta(n_t,t;c)\)
over \(t\in[0,1]\).
We solve this ODE using the explicit midpoint
method~\cite{hairer1993solving} with \(S\) steps.
Empirically, we observed midpoint integration achieves higher synthesis
fidelity than Euler at low NFE budgets (see Supplementary Section D.2).

\begin{figure}[t]
    \centering
    \includegraphics[width=\linewidth]{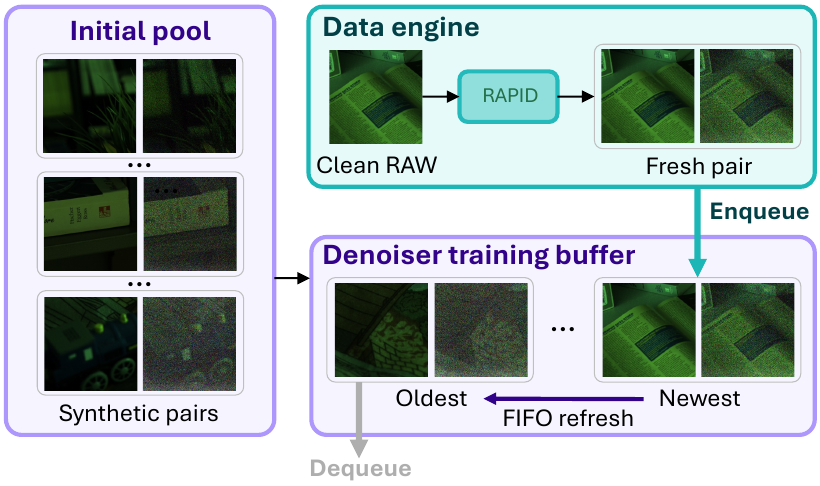}
    \caption{\textbf{Pseudo-online denoiser training.}
    A pre-generated pool of synthetic clean--noisy pairs initializes the
    denoiser training buffer.
    The data engine runs concurrently with denoiser training, 
    generating fresh pairs that replace the oldest entries
    through first-in, first-out (FIFO) updates.}
    \label{fig:online}
\end{figure}

\subsection{Pseudo-Online Denoiser Training}
\label{subsec:online}
Following prior work~\cite{wei2021physics,lu2025dark}, we evaluate the utility of 
synthesized noise through downstream denoising: we train a denoiser on synthetic 
clean--noisy pairs and evaluate its ability to recover clean images from real noisy 
observations.
During denoising training, exposure to diverse noise realizations can improve
denoising performance~\cite{feng2023learnability}.
However, the high sampling cost of diffusion-based approaches~\cite{lu2025dark} 
makes frequent regeneration of training samples expensive.
RAPID's few-step synthesis substantially reduces this cost, enabling a pseudo-online 
strategy that generates fresh samples concurrently with denoiser training and 
incrementally refreshes the training data.

As illustrated in~\Cref{fig:online}, we initialize a fixed-capacity
training buffer with pre-generated synthetic clean--noisy RAW pairs.
During denoiser training, a data engine simultaneously uses the trained generator to 
synthesize new noise realizations for sampled clean RAW images.
After each training epoch, the newly generated pairs are enqueued into the 
buffer while the oldest pairs are removed through a first-in, first-out (FIFO)
mechanism.
The denoiser samples training batches from this evolving buffer, encountering 
fresh noise realizations without requiring a large pre-generated dataset or 
noise synthesis after every training iteration.
In our implementation, the data engine can run concurrently with denoiser
training on the same GPU.

\section{Experiments}
\label{sec:experiments}

\subsection{Experimental Setup}
\label{subsec:setup}

\paragraph{Datasets.}
We conducted experiments on three real-world low-light RAW datasets: SID~\cite{chen2018learning}, ELD~\cite{wei2021physics}, and
LRID~\cite{feng2023learnability}.
On SID, we used 1,865 real clean--noisy pairs from the Sony A7S II training split to train 
the noise generator and clean images from the same split to synthesize denoiser training 
data.
Following the evaluation protocol of previous work~\cite{lu2025dark,feng2026learning}, 
we evaluated on 129 SID image pairs, comprising 40, 40, and 49 pairs at exposure ratios 
of $\times100$, $\times250$, and $\times300$, respectively.
We further evaluated the trained denoisers on 60 image pairs from the Sony 
A7S II subset of ELD, with 30 pairs each at exposure ratios of $\times100$ and 
$\times200$.

We also conducted noise modeling and denoising experiments on LRID, captured with a 
Redmi K30 smartphone equipped with a Sony IMX686 sensor.
Following the split used by PNNP~\cite{feng2023learnability,feng2026learning}, we used
124 training scenes (73 indoor and 51 outdoor), covering 11 subset--gain settings 
(five and three in two indoor subsets, and three in an outdoor subset) and
474 scene--gain combinations.
Each combination contains 10 repeated noisy captures paired with the corresponding 
clean reference, yielding 4,740 training pairs.
Following prior work~\cite{lu20262,feng2026learning}, we evaluated on 63 image pairs 
from nine indoor scenes at digital gains of $\times1$, $\times2$, $\times4$, 
$\times8$, and $\times16$, and six outdoor scenes at $\times1$, $\times2$, 
and $\times4$.
These digital gains correspond to effective exposure ratios of $\times64$, 
$\times128$, $\times256$, $\times512$, and $\times1024$, respectively.

\paragraph{Baselines.}
We compared RAPID with representative noise synthesis methods, including three 
learning-based methods (NoiseFlow~\cite{abdelhamed2019noise}, 
LRD~\cite{zhang2023towards}, and NoiseDiff~\cite{lu2025dark})
and four physics-based methods (PG~\cite{foi2008practical}, ELD~\cite{wei2021physics},
2-shots~\cite{lu20262}, and PNNP~\cite{feng2026learning}).
For NoiseDiff, we used its 1,000-step DDPM configuration rather than
the accelerated 100-step DDIM variant, which was reported to yield less accurate
noise distributions and lower downstream denoising performance~\cite{lu2025dark}.
For the physics-based baselines, noisy training samples were generated on the fly
using newly sampled noise at each training iteration.
A denoiser trained on real clean--noisy pairs serves as a supervised reference.
%

On SID and ELD, we used checkpoints reproduced by~\cite{lu2025dark} 
for the real-pair, PG, and NoiseFlow baselines, and official checkpoints for the
remaining baselines.
On LRID, we reproduced the real-pair and PG baselines and used the ELD checkpoint 
provided by~\cite{feng2026learning}, along with official checkpoints for 2-shots and PNNP.
All checkpoints were evaluated using the same evaluation code.

\paragraph{Implementation details.}
We adopted the U-Net model in SID~\cite{chen2018learning} for the denoiser.
Both the noise generator and the denoiser were trained using the Adam 
optimizer~\cite{kingma2014adam} on four-channel packed Bayer RAW images.
The generator used $512\times512$ patches cropped from full-resolution packed
RAW images, while the denoiser used random $256\times256$ crops from the synthesized
$512\times512$ patch pairs.
We estimated the PG prior parameters using $K=5$ clean--noisy RAW pairs per ISO.
The noise generator was trained  for 500 epochs with a batch size
of 12 and a learning rate of $1\times10^{-4}$ on three NVIDIA RTX A6000 GPUs.
Noise synthesis used the explicit midpoint solver with $S=10$ steps.

For denoiser training, we initialized the buffers with synthetic patch pairs 
generated on a single NVIDIA H100 GPU (14,880 for SID and 14,220 for LRID).
We used 10 clean images per ISO--ratio setting for SID and one clean image 
per scene--gain combination for LRID.
Our default RAPID denoiser configuration used 1,500 epochs and $L_1$ loss, with a 
batch size of 12 and a learning rate of $2\times10^{-4}$.
The denoiser training and the data engine ran concurrently on a single 
NVIDIA H100 GPU, with the data engine generating new pairs in batches of 24.
After each epoch, newly generated pairs replaced an equal number of the oldest
buffer entries, with an estimated refresh rate of 3--5\% per epoch.
We used the final-epoch checkpoints of both networks for evaluation.

\paragraph{Evaluation.}
We evaluated denoising performance using peak signal-to-noise ratio (PSNR) and 
structural similarity (SSIM) in RAW space after illuminance correction.
We assessed noise fidelity using symmetric Kullback--Leibler (KL) divergence 
and the Wasserstein-1 distance ($W_1$) between synthetic and real noise distributions.
Additional evaluation details are provided in supplementary Section C.

\subsection{Denoising Performance Comparison}
\label{subsec:denoising}

\begin{table*}[!t]
\centering
\setlength{\tabcolsep}{6pt}
\renewcommand{\arraystretch}{1}
\caption{Quantitative comparison on SID and ELD.
For each setting, the left and right columns report PSNR (dB) and SSIM, 
respectively; higher is better for both.
The top three distinct values within each group and setting
are highlighted in \colorbox{rankfirst}{first}, \colorbox{ranksecond}{second}, 
and \colorbox{rankthird}{third} colors.}
\resizebox{\linewidth}{!}{%
    \begin{tabular}{l|cc|cc|cc|cc|cc|cc|cc}
    \hline
    \multirow{2}{*}{Method}
    & \multicolumn{8}{c|}{SID}
    & \multicolumn{6}{c}{ELD} \\
    \cline{2-15}
    
    & \multicolumn{2}{c|}{$\times100$}
    & \multicolumn{2}{c|}{$\times250$}
    & \multicolumn{2}{c|}{$\times300$}
    & \multicolumn{2}{c|}{Overall}
    & \multicolumn{2}{c|}{$\times100$}
    & \multicolumn{2}{c|}{$\times200$}
    & \multicolumn{2}{c}{Overall} \\
    \Xhline{2.5\arrayrulewidth}

    \multicolumn{15}{l}{\textbf{A. Methods without additional calibration frames}} \\
    \hline

    Real pair
    & \third{42.95}  & \second{0.9584}
    & \second{40.27} & \third{0.9429}
    & \third{37.32}  & \second{0.9278}
    & \third{39.98}  & \second{0.9420}
    & \third{45.52}  & \second{0.9768}
    & \third{41.70}  & \second{0.9123}
    & \third{43.61}  & \third{0.9445} \\

    PG~\cite{foi2008practical}
    & 41.05 & 0.9359
    & 36.63 & 0.8848
    & 33.34 & 0.8106
    & 36.75 & \third{0.8725}
    & 44.28 & 0.9360
    & 41.16 & 0.8851
    & 42.72 & 0.9105 \\

    NoiseFlow~\cite{abdelhamed2019noise}
    & 40.20 & 0.9254
    & 36.15 & 0.8700
    & 33.27 & 0.8033
    & 36.31 & 0.8619
    & 43.31 & 0.9414
    & 40.26 & 0.8854
    & 41.79 & 0.9134 \\

    NoiseDiff~\cite{lu2025dark}
    & \second{43.30} & \third{0.9579}
    & \first{40.53}  & \second{0.9437}
    & \second{37.68} & \first{0.9282}
    & \second{40.30} & \first{0.9422}
    & \second{45.79} & \third{0.9723}
    & \first{42.25}  & \first{0.9244}
    & \second{44.02} & \first{0.9484} \\

    \textbf{RAPID}
    & \first{43.52}  & \first{0.9587}
    & \third{40.23}  & \first{0.9438}
    & \first{37.76}  & \third{0.9275}
    & \first{40.31}  & \first{0.9422}
    & \first{46.36}  & \first{0.9819}
    & \second{41.87} & \third{0.9097}
    & \first{44.11}  & \second{0.9458} \\

    \Xhline{2.5\arrayrulewidth}
    \multicolumn{15}{l}{\textbf{B. Methods with additional calibration frames}} \\
    \hline
    
    ELD~\cite{wei2021physics}
    & 41.95 & 0.9530
    & 39.44 & 0.9307
    & 36.36 & 0.9114
    & 39.05 & 0.9303
    & 45.45 & 0.9754
    & 43.43 & 0.9544
    & 44.44 & 0.9649 \\
    
    LRD~\cite{zhang2023towards}
    & 43.16 & 0.9581
    & 40.69 & 0.9406
    & 37.48 & 0.9190
    & 40.23 & 0.9378
    & 46.16 & 0.9829
    & 43.91 & 0.9677
    & 45.04 & \third{0.9753} \\

    2-shots~\cite{lu20262}
    & 43.57        & 0.9607
    & 41.24        & 0.9449
    & 37.77        & 0.9287
    & \third{40.64} & 0.9437
    & \third{47.13} & \second{0.9860}
    & \third{44.89} & \third{0.9693}
    & 46.01        & \second{0.9776} \\

    PNNP$^{\dagger}$~\cite{feng2026learning}
    & \third{43.63}  & \first{0.9614}
    & \first{41.49}  & \first{0.9498}
    & \first{38.01}  & \first{0.9353}
    & \second{40.83} & \first{0.9479}
    & \second{47.31} & \first{0.9877}
    & \first{45.47}  & \first{0.9791}
    & \first{46.39}  & \first{0.9834} \\

    NoiseDiff$^{*}$~\cite{lu2025dark}
    & \second{43.92} & \third{0.9609}
    & \third{41.28}  & \third{0.9458}
    & \third{37.94}  & \third{0.9300}
    & \second{40.83} & \third{0.9444}
    & 46.95         & 0.9785
    & \second{45.11} & \second{0.9713}
    & \third{46.03}  & 0.9749 \\

    \textbf{RAPID$^{*}$}
    & \first{43.98}  & \second{0.9613}
    & \second{41.43} & \second{0.9489}
    & \second{37.96} & \second{0.9311}
    & \first{40.90}  & \second{0.9460}
    & \first{47.34}  & \third{0.9847}
    & \third{44.89}  & 0.9620
    & \second{46.11} & 0.9734 \\

    \hline
    \end{tabular}%
}
\par\vspace{3pt}
\begin{minipage}{\linewidth}
\footnotesize
$^{*}$ With DSC and SNA.\\
$\dagger$ PNNP used ELD validation performance for checkpoint
selection and periodic reloading of the best-performing weights
during denoiser training.
\end{minipage}
\label{tab:sid}
\end{table*}

\begin{table*}[!h]
\centering
\setlength{\tabcolsep}{4pt}
\renewcommand{\arraystretch}{1}
\caption{Quantitative comparison on LRID.
Each column pair reports PSNR (dB) and SSIM, with the top three
distinct values highlighted in the same way as in~\Cref{tab:sid}.
LRID uses a smartphone sensor with smaller paired-image photometric discrepancies
and more localized noise correlations than SID (see Supplementary Section E).}
\resizebox{\linewidth}{!}{%
    \begin{tabular}{l|cc|cc|cc|cc|cc|cc|cc|cc}
    \hline
    \multirow{2}{*}{Method}
    & \multicolumn{10}{c|}{Indoor}
    & \multicolumn{6}{c}{Outdoor} \\
    \cline{2-17}

    & \multicolumn{2}{c|}{$\times64$}
    & \multicolumn{2}{c|}{$\times128$}
    & \multicolumn{2}{c|}{$\times256$}
    & \multicolumn{2}{c|}{$\times512$}
    & \multicolumn{2}{c|}{$\times1024$}
    & \multicolumn{2}{c|}{$\times64$}
    & \multicolumn{2}{c|}{$\times128$}
    & \multicolumn{2}{c}{$\times256$} \\
    \Xhline{2.5\arrayrulewidth}

    Real pair
    & \third{48.96} & \third{0.9912}
    & \third{47.34} & \third{0.9868}
    & 45.11        & \second{0.9800}
    & 42.76        & \third{0.9665}
    & 40.42        & \third{0.9461}
    & 45.41        & \third{0.9875}
    & 43.74        & \third{0.9819}
    & 42.68        & \third{0.9707} \\

    PG~\cite{foi2008practical}
    & 48.51 & 0.9904
    & 46.92 & 0.9845
    & 44.57 & 0.9733
    & 41.81 & 0.9496
    & 38.53 & 0.9046
    & 45.24 & 0.9844
    & 43.86 & 0.9752
    & 41.91 & 0.9547 \\

    ELD~\cite{wei2021physics}
    & 48.19 & 0.9894
    & 46.64 & 0.9821
    & 44.34 & 0.9700
    & 41.33 & 0.9283
    & 37.73 & 0.8732
    & 45.18 & 0.9853
    & 43.81 & 0.9774
    & 41.68 & 0.9504 \\

    2-shots~\cite{lu20262}
    & \second{49.47} & \second{0.9920}
    & \second{47.72} & \second{0.9869}
    & \second{45.50} & \third{0.9788}
    & \second{43.23} & 0.9660
    & \second{40.76} & 0.9400
    & \second{46.31} & \second{0.9881}
    & \first{44.76}  & 0.9802
    & \third{42.72}  & 0.9581 \\

    PNNP~\cite{feng2026learning}
    & 48.82         & 0.9909
    & 47.24         & 0.9865
    & \third{45.21}  & \second{0.9800}
    & \third{42.88}  & \second{0.9668}
    & \third{40.53}  & \second{0.9469}
    & \third{45.81}  & \third{0.9875}
    & \third{44.45}  & \second{0.9822}
    & \second{42.79} & \first{0.9727} \\

    \textbf{RAPID}
    & \first{49.76}  & \first{0.9923}
    & \first{47.99}  & \first{0.9880}
    & \first{45.81}  & \first{0.9824}
    & \first{43.54}  & \first{0.9700}
    & \first{41.07}  & \first{0.9521}
    & \first{46.53}  & \first{0.9889}
    & \second{44.64} & \first{0.9840}
    & \first{42.80}  & \second{0.9725} \\

    \hline
    \end{tabular}%
}
\label{tab:lrid}
\end{table*}

\paragraph{Quantitative comparison.}
\Cref{tab:sid} reports denoising performance on SID and ELD, with methods grouped by 
their use of additional calibration frames.
Following NoiseDiff~\cite{lu2025dark}, we additionally evaluated RAPID with dark shading 
correction (DSC) and shot noise augmentation (SNA)~\cite{feng2023learnability}, 
using additional dark frames to estimate the dark shading\footnote{Implementation details are provided in the supplementary Section C.}.
In the SID and ELD comparisons, these configurations are denoted by RAPID$^{*}$ and 
NoiseDiff$^{*}$.
Without additional calibration frames, RAPID achieves denoising performance
comparable to NoiseDiff with substantially faster noise generation, as evaluated 
in~\Cref{subsec:kl}.
With DSC and SNA, RAPID$^{*}$ achieves the highest overall PSNR on SID and the 
second-highest overall PSNR on ELD.
PNNP also performs strongly on both datasets, but its denoiser training used ELD 
validation performance for checkpoint selection and periodic reloading of the 
best-performing weights~\cite{feng2026learning}.
RAPID used the final checkpoint without ELD-based model selection, so the ELD results 
are not obtained under fully matched training protocols.

\Cref{tab:lrid} presents the results on LRID.
NoiseDiff was omitted from the LRID comparison as no official LRID-trained models are 
available, and the cost of retraining the generator and synthesizing the
denoiser training data makes full reproduction impractical 
within our computational budget.
All compared methods on LRID, including RAPID, used DSC for a consistent comparison; 
we omit the asterisk because DSC is shared across methods.
RAPID achieves the best overall denoising performance on LRID, ranking first in 
seven of eight settings for each metric.

We observe that the relative performance of different methods varies across datasets.
For example, PNNP performs strongly on SID and ELD but falls behind RAPID on LRID.
Our analysis of SID and LRID identifies differences in paired-observation consistency 
and spatial noise structure that may contribute to this variation, where details are 
provided in the supplementary Section E.

\begin{figure*}[t]
    \centering
    \includegraphics[width=0.82\linewidth]{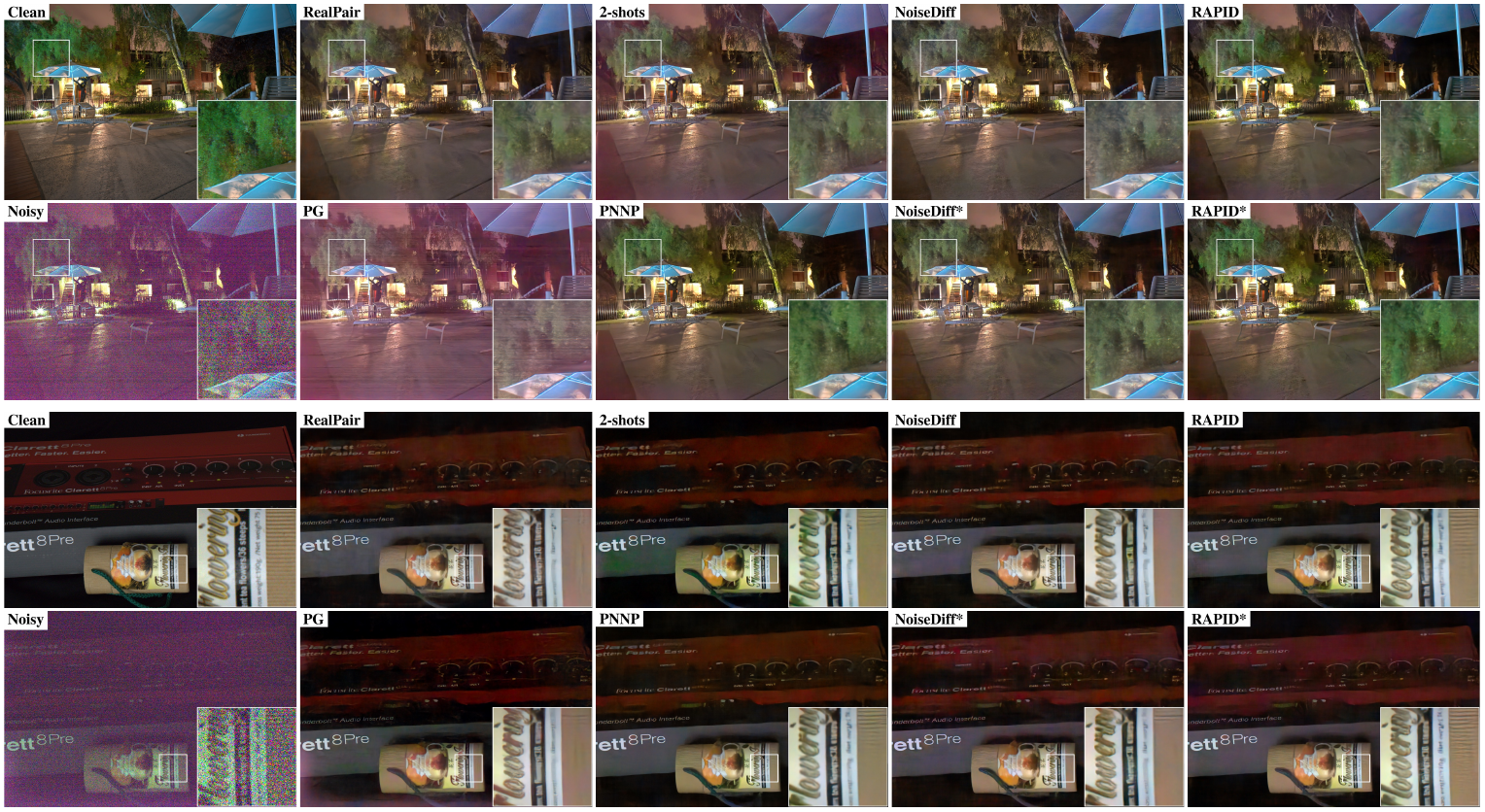}
    \caption{\textbf{Qualitative comparison on SID at $\boldsymbol{\times300}$.}
    The top and bottom examples show outdoor and indoor scenes, respectively.
    $^*$ denotes variants using DSC and SNA.
    RAPID effectively suppresses noise while preserving colors and fine details.
    Zoom in for details.}
    \label{fig:sid}
\end{figure*}

\begin{figure}[t]
    \centering
    \includegraphics[width=\linewidth]{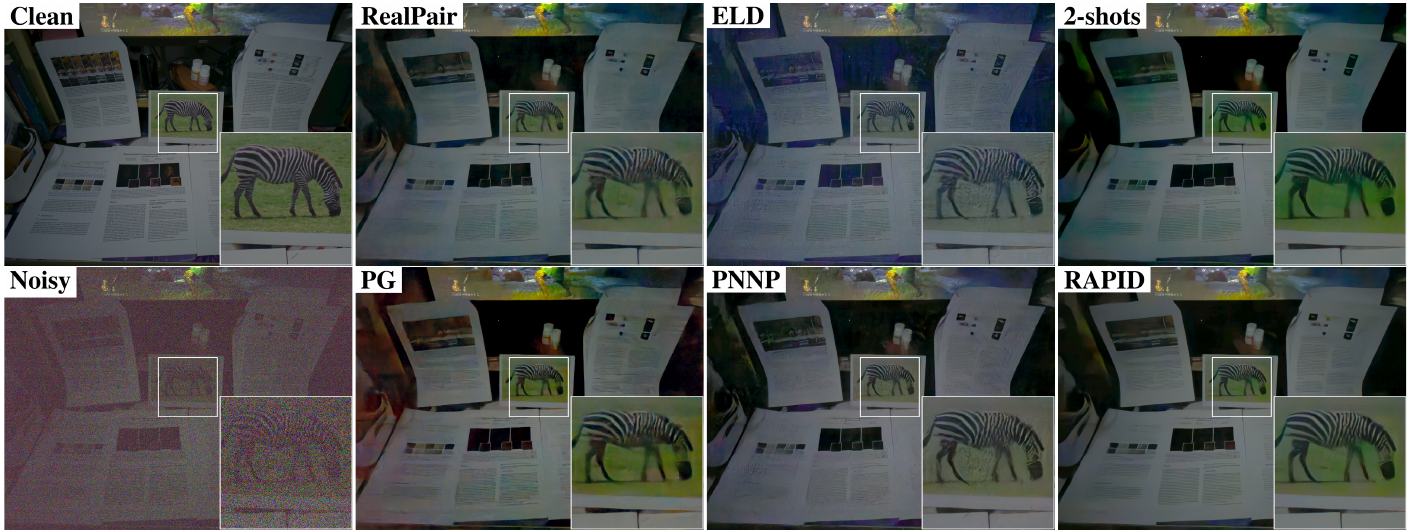}
    \caption{\textbf{Qualitative comparison on LRID-Indoor at
    digital gain $\boldsymbol{\times 8}$ (exposure ratio
    $\boldsymbol{\times 512}$).}
    All images are brightened equally for visualization.
    Compared with other baselines, RAPID preserves colors and fine structures with
    fewer visible artifacts.
    Zoom in for details.}   
    \label{fig:lrid}
\end{figure}

\paragraph{Qualitative comparison.}
\Cref{fig:sid,fig:lrid} present qualitative comparisons with selected representative 
baselines.
For visualization, all RAW outputs were processed using the same ISP pipeline.
Following prior work~\cite{lu2025dark,lu20262,feng2026learning}, 
illuminance correction was applied to the output before post-processing.
Physics-based baselines, such as PG and ELD, show noticeable color distortions.
Although 2-shots and NoiseDiff improve noise suppression, color discrepancies 
and loss of fine details remain.
PNNP produces results comparable to RAPID on SID, but exhibits artifacts in fine 
structures on LRID.
In contrast, RAPID achieves effective noise suppression with faithful color preservation
and fine-detail preservation on both datasets.
Additional qualitative comparisons are provided in supplementary Section D.3.

\begin{table}[!t]
\centering
\setlength{\tabcolsep}{2.4pt}
\renewcommand{\arraystretch}{1.1}
\caption{Data efficiency of RAPID's noise generator on SID.
Training pairs denotes the number of real pairs used to train the generator. 
Each column pair reports downstream denoising PSNR (dB) and SSIM.}
\resizebox{\linewidth}{!}
{%
    \begin{tabular}{c|cc|cc|cc|cc}
    \hline
    \makecell{Training\\pairs}
    & \multicolumn{2}{c|}{$\times100$}
    & \multicolumn{2}{c|}{$\times250$}
    & \multicolumn{2}{c|}{$\times300$}
    & \multicolumn{2}{c}{Overall} \\
    \Xhline{2.5\arrayrulewidth}

    1,865
    & 43.52 & 0.9587
    & 40.23 & 0.9438
    & 37.76 & 0.9275
    & 40.31 & 0.9422 \\

    310
    & 43.28 & 0.9584
    & 40.42 & 0.9414
    & 37.62 & 0.9250
    & 40.24 & 0.9404 \\

    \hline
    \end{tabular}%
}
\label{tab:sid-5shot}
\end{table}

\subsection{Data Efficiency and Cross-Sensor Transfer}
\label{subsec:fewshot}
Since the physics-based prior already captures dominant sensor-noise statistics, we 
hypothesize that learning the remaining discrepancies requires relatively 
few real clean--noisy pairs.
These learned corrections may also capture noise characteristics shared across sensors, 
supporting adaptation through few-shot fine-tuning.

\paragraph{Limited-data training.}
We trained the RAPID noise generator from scratch on SID using only five real 
clean--noisy pairs per ISO--ratio setting, yielding 310 pairs across 62 settings, 
compared with 1,865 pairs in the full training set.
The data used for physics prior calibration were drawn from this sampled subset.
Only noise-model training was restricted to these 310 pairs, while clean images for 
denoiser data synthesis were drawn from the full training split.
As shown in~\Cref{tab:sid-5shot}, using only 16.6\% of the training data
decreases overall denoising PSNR by only 0.07~dB, from 40.31 to 40.24~dB, while 
SSIM decreases from 0.9422 to 0.9404.
RAPID retains competitive downstream denoising performance with substantially fewer 
real training pairs.

\paragraph{Cross-sensor adaptation.}
We evaluated adaptation from SID to LRID using only 55 real training pairs (1.16\% of
the full LRID training set), sampling five pairs for each of the 11 subset--gain
settings.
We recalibrated PG parameters using data drawn from these pairs.
We compared training the noise generator from scratch (Few-shot) with fine-tuning the 
full-data SID model for 200 epochs (Transfer), using the same LRID pairs.
We included training on the full LRID dataset (Full) and 2-shots~\cite{lu20262}, a 
strong baseline in~\Cref{tab:lrid}, as references.
As shown in~\Cref{tab:lrid-5shot}, RAPID trained on 55 pairs achieves 
performance broadly comparable to 2-shots.
Fine-tuning from SID-pretrained weights further improves PSNR in six of the eight 
settings and SSIM in seven compared with training from scratch.
Overall, the transferred model performs comparably to its full-data counterpart.

Together, these results demonstrate RAPID's ability to learn from limited paired data 
and adapt to a new sensor through few-shot fine-tuning.
The fine-tuning details and additional visual results are provided in supplementary
Sections C and D.3, respectively.

\begin{table}[t]
\centering
\setlength{\tabcolsep}{2pt}
\renewcommand{\arraystretch}{1.08}
\caption{Cross-sensor adaptation from SID to LRID.
Each column pair reports denoising PSNR (dB) and SSIM.
The top two distinct values are highlighted in
\colorbox{rankfirst}{first} and
\colorbox{ranksecond}{second} colors.}
\resizebox{\linewidth}{!}{%
    \begin{tabular}{cc|cc|cc|cc|cc}
    \hline
    & \multirow{2}{*}{Ratio}
    & \multicolumn{2}{c|}{\multirow{2}{*}{2-shots~\cite{lu20262}}}
    & \multicolumn{6}{c}{RAPID} \\
    \cline{5-10}
    & & \multicolumn{2}{c|}{}
    & \multicolumn{2}{c|}{Full}
    & \multicolumn{2}{c|}{Few-shot}
    & \multicolumn{2}{c}{Transfer} \\
    \Xhline{2.5\arrayrulewidth}

    \multirow{5}{*}{\rotatebox[origin=c]{90}{Indoor}}
    & $\times64$
    & 49.47          & 0.9920
    & \first{49.76}  & \first{0.9923}
    & 49.56  & 0.9918
    & \second{49.71} & \second{0.9922} \\

    & $\times128$
    & 47.72  & 0.9869
    & \first{47.99}  & \second{0.9880}
    & 47.52          & 0.9867
    & \second{47.95} & \first{0.9882} \\

    & $\times256$
    & 45.50          & 0.9788
    & \first{45.81}  & \second{0.9824}
    & 45.60  & 0.9816
    & \second{45.73} & \first{0.9825} \\

    & $\times512$
    & 43.23  & 0.9660
    & \first{43.54}  & 0.9700
    & 43.13          & \second{0.9705}
    & \second{43.39} & \first{0.9713} \\

    & $\times1024$
    & \second{40.76} & 0.9400
    & \first{41.07}  & \first{0.9521}
    & 40.55          & \second{0.9484}
    & 40.60  & 0.9455 \\

    \hline

    \multirow{3}{*}{\rotatebox[origin=c]{90}{Outdoor}}
    & $\times64$
    & 46.31  & 0.9881
    & \first{46.53}  & \first{0.9889}
    & \second{46.44} & 0.9884
    & 46.30          & \second{0.9888} \\

    & $\times128$
    & \second{44.76} & 0.9802
    & 44.64  & \first{0.9840}
    & \first{44.80}  & \second{0.9820}
    & 44.36          & \first{0.9840} \\

    & $\times256$
    & 42.72          & 0.9581
    & \second{42.80} & 0.9725
    & 42.76  & \second{0.9731}
    & \first{42.87}  & \first{0.9751} \\

    \hline
    \end{tabular}%
}
\label{tab:lrid-5shot}
\end{table}

\subsection{Noise Synthesis Fidelity and Efficiency}
\label{subsec:kl}

\paragraph{Noise synthesis fidelity.}
\Cref{tab:kl} presents noise synthesis fidelity under full-data and limited-data 
training.
We computed these metrics on the same 45 SID test pairs for all methods, randomly 
sampling one pair per ISO--ratio setting.
The limited-data setting follows the five-pairs-per-ISO--ratio protocol described 
in~\Cref{subsec:fewshot}.
With full training data, RAPID achieves fidelity comparable to NoiseDiff, with 
NoiseDiff obtaining lower KL divergence and RAPID achieving lower $W_1$ across 
all exposure ratios.
Under limited-data training, RAPID outperforms NoiseDiff in both metrics across all 
exposure ratios.
Notably, reducing the training data increases NoiseDiff's overall KL divergence by 
54.8\%, while RAPID's increases by only 18.3\%.
Similarly, overall $W_1$ increases by 17.2\% for NoiseDiff, compared with 11.8\% for 
RAPID.
The smaller degradation in both metrics demonstrates that RAPID preserves noise 
synthesis fidelity more effectively than NoiseDiff when paired training data are 
limited.

\begin{table}[t]
\centering
\setlength{\tabcolsep}{4.5pt}
\renewcommand{\arraystretch}{1}
\caption{Noise synthesis fidelity and efficiency on SID.
In A/B, each column pair reports KL divergence
($\times10^{2}$) and $W_1$ ($\times10^{3}$); lower is better.
C reports sampling efficiency for batches of 24
$512\times512$ RAW patches on one NVIDIA H100 GPU.
Better values are highlighted in blue.}
\resizebox{\linewidth}{!}{%
    \begin{tabular}{l|cc|cc|cc|cc}
    \hline
    Method
    & \multicolumn{2}{c|}{$\times100$}
    & \multicolumn{2}{c|}{$\times250$}
    & \multicolumn{2}{c|}{$\times300$}
    & \multicolumn{2}{c}{Overall} \\
    \Xhline{2.5\arrayrulewidth}

    \multicolumn{9}{l}{\textbf{A. Synthesis Fidelity under Full-data training}} \\
    \hline
    NoiseDiff~\cite{lu2025dark}
    & \first{1.94} & 2.91
    & \first{5.59} & 5.20
    & \first{9.45} & 7.00
    & \first{6.17} & 5.30 \\

    RAPID
    & 2.06 & \first{2.80}
    & 5.84 & \first{5.06}
    & 10.02 & \first{6.64}
    & 6.51 & \first{5.08} \\

    \Xhline{2.5\arrayrulewidth}
    \multicolumn{9}{l}{\textbf{B. Synthesis Fidelity under Limited-data training}} \\
    \hline
    NoiseDiff~\cite{lu2025dark}
    & 3.72 & 3.81
    & 8.59 & 6.47
    & 14.18 & 7.68
    & 9.55 & 6.21 \\

    RAPID
    & \first{2.10} & \first{3.14}
    & \first{6.10} & \first{5.38}
    & \first{12.64} & \first{7.62}
    & \first{7.70} & \first{5.68} \\

    \Xhline{2.5\arrayrulewidth}
    \multicolumn{9}{l}{\textbf{C. Sampling efficiency}} \\
    \hline
    Method
    & \multicolumn{2}{c|}{NFE$\downarrow$}
    & \multicolumn{4}{c|}{Time (s/batch)$\downarrow$}
    & \multicolumn{2}{c}{Speedup$\uparrow$} \\
    \hline
    NoiseDiff~\cite{lu2025dark}
    & \multicolumn{2}{c|}{1,000}
    & \multicolumn{4}{c|}{270.97}
    & \multicolumn{2}{c}{$1.0\times$} \\

    RAPID
    & \multicolumn{2}{c|}{\first{20}}
    & \multicolumn{4}{c|}{\first{8.10}}
    & \multicolumn{2}{c}{\first{$33.5\times$}} \\
    \hline
    \end{tabular}%
}
\label{tab:kl}
\end{table}

\begin{table}[t]
\centering
\setlength{\tabcolsep}{2pt}
\renewcommand{\arraystretch}{1.15}
\caption{Ablation of PG initialization and pseudo-online pool
refreshing on SID.
Each column pair reports PSNR (dB) and SSIM.
The best values are highlighted in blue.}
\resizebox{\linewidth}{!}{%
    \begin{tabular}{cc|cc|cc|cc|cc}
    \hline
    \makecell{PG\\init.}
    & \makecell{Pool\\refresh}
    & \multicolumn{2}{c|}{$\times100$}
    & \multicolumn{2}{c|}{$\times250$}
    & \multicolumn{2}{c|}{$\times300$}
    & \multicolumn{2}{c}{Overall} \\
    \Xhline{2.5\arrayrulewidth}

    -- & $\checkmark$
    & 38.99 & 0.9222
    & 37.39 & 0.9170
    & 35.50 & 0.8827
    & 37.17 & 0.9056 \\

    $\checkmark$ & --
    & 43.25 & 0.9585
    & 40.03 & 0.9423
    & 37.62 & \first{0.9279}
    & 40.11 & 0.9419 \\

    $\checkmark$ & $\checkmark$
    & \first{43.52} & \first{0.9587}
    & \first{40.23} & \first{0.9438}
    & \first{37.76} & 0.9275
    & \first{40.31} & \first{0.9422} \\

    \hline
    \end{tabular}%
}
\label{tab:ablation}
\end{table}

\paragraph{Sampling efficiency.}
In~\Cref{tab:kl}C, we benchmarked synthesis speed using batches of 24 RAW patches of 
size $512\times512$ on the SID dataset with a single NVIDIA H100 GPU.
RAPID uses 10 explicit midpoint steps, requiring only 20 network function evaluations 
(NFE), compared with 1,000 for NoiseDiff.
This reduces NFE by 98\% and synthesis time from 270.97 to 8.10 seconds per batch, 
yielding a $33.5\times$ speedup while maintaining comparable synthesis fidelity.

We further estimated the initial data preparation time under the respective synthesis
protocols on a single NVIDIA H100 GPU.
Based on the measured speed, initializing RAPID's SID training buffer with 
14,880 synthetic patch pairs requires approximately 1.40 hours.
In comparison, NoiseDiff's offline synthesis protocol uses the full SID training set 
and additional samples for underrepresented camera settings~\cite{lu2025dark}, 
yielding 61,680 patch pairs.
Generating this offline pool would require approximately 193.44 hours on the same GPU.
By combining fast synthesis with the pseudo-online strategy, RAPID significantly
reduces the initial preparation time, supporting flexible and practical deployment.
Additional comparisons and analysis are provided in supplementary Section D.1.

\subsection{Ablation Studies}
\label{subsec:ablation}
To ablate key components of our approach, we evaluated two variants of RAPID on 
SID: one replaced the PG prior with a standard Gaussian source, and the other offline 
reference used a fixed RAPID-generated pool and followed NoiseDiff's data preparation
and denoiser training protocol~\cite{lu2025dark} (see Supplementary Section C).
As shown in~\Cref{tab:ablation}, removing physics initialization substantially 
degrades denoising performance.
Despite a smaller initial pool, the complete pseudo-online configuration 
achieves 0.20 dB higher overall PSNR than the offline configuration.

\begin{figure}[t]
    \centering
    \includegraphics[width=\linewidth]{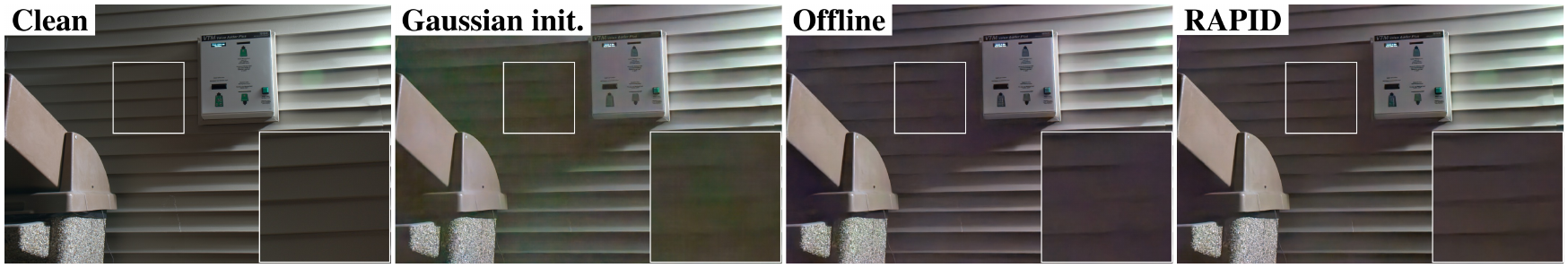}
    \caption{\textbf{Qualitative ablation on SID at $\boldsymbol{\times300}$.}
    ``Gaussian init.'' replaces the physics-based prior with a standard
    Gaussian source, and ``Offline'' replaces pseudo-online training with
    a fixed synthetic data pool.
    Zoom in for details.}
    \label{fig:ablation}
\end{figure}

Qualitative comparisons in~\Cref{fig:ablation} further show that the complete 
RAPID model better preserves image details than either variant, illustrating the 
complementary benefits of physics initialization and pseudo-online training.

\section{Conclusion}
\label{sec:conclusion}
We presented RAPID, an efficient RAW noise synthesis framework based
on physics-initialized dynamics for low-light denoising.
By learning transport dynamics through conditional flow matching, RAPID 
transforms a physics-based noise prior into the real sensor noise 
distribution, enabling high-fidelity synthesis with fast few-step sampling.
This efficiency further enables pseudo-online training, which progressively refreshes 
synthetic noise realizations during denoiser optimization.
Experiments demonstrate high-fidelity noise synthesis and state-of-the-art downstream 
denoising performance across multiple datasets and evaluation settings, with a
$33.5\times$ sampling speedup over the diffusion-based approach.
RAPID also maintains strong performance with limited paired data and supports few-shot
cross-sensor adaptation.
A limitation of RAPID is its reliance on paired clean--noisy observations for training
and adaptation; future work could explore learning from unpaired data.

\section*{LLM Usage Statement}
We used OpenAI ChatGPT, Codex, and Anthropic Claude to assist with code development, 
result analysis, and manuscript preparation.
The authors critically reviewed the tool outputs and take full responsibility for 
all submitted content.

{
    \small
    \bibliographystyle{ieeenat_fullname}
    \bibliography{main}
}


\end{document}


\maketitlesupplementary

\appendix

\renewcommand{\theequation}{S\arabic{equation}}
\renewcommand{\thefigure}{S\arabic{figure}}
\renewcommand{\thetable}{S\arabic{table}}
\renewcommand{\theproposition}{S\arabic{proposition}}

\section{Proof of Proposition 1}
\label{sec:supp_proof}

\begin{proof}
We first fix the condition $c$ and let $U=n_1-n_0$.
For fixed $t$, $U$ and $n_t=(1-t)n_0+tn_1$ are jointly Gaussian with zero means.
Omitting conditioning on $(t,c)$, their covariances are
\begin{equation}
\begin{aligned}
D_t
&=\operatorname{Cov}(n_t)
=(1-t)^2\Sigma_0+t^2\Sigma_1,\\
C_t
&=\operatorname{Cov}(U,n_t)
=t\Sigma_1-(1-t)\Sigma_0,
\end{aligned}
\label{eq:supp_covariances}
\end{equation}
where conditional independence eliminates the
cross-covariance terms.
Since $D_t$ is positive definite, the Gaussian
conditional-mean formula gives the population minimizer
of the squared CFM loss~\cite{lipman2022flow,tong2023improving}:
\begin{equation}
v^*(n,t;c)
=
\mathbb{E}[U\mid n_t=n,t,c]
=
C_tD_t^{-1}n.
\label{eq:supp_gaussian_velocity}
\end{equation}
Both matrices are diagonal, so
$v_i^*(n,t;c)=a_i(t)n_i$, with
\begin{equation}
a_i(t)
=
\frac{t-(1-t)\rho_i^2}
{(1-t)^2\rho_i^2+t^2},
\qquad
\rho_i=\frac{\sigma_{0,i}}{\sigma_{1,i}}.
\label{eq:supp_velocity_coefficient}
\end{equation}

Considering the Euler solver with $S$ steps, let step size $h=1/S$, $t_k=kh$, 
and $\widehat n_0=n_0$.
Explicit Euler integration gives
\begin{equation}
\widehat n_{k+1,i}
=
\left(1+h\,a_i(t_k)\right)\widehat n_{k,i},
\qquad k=0,\ldots,S-1.
\label{eq:supp_euler_update}
\end{equation}
Define $w_i(t)=(\rho_i(1-t),t)^\top$, and let
$\theta_i(t)$ denote its angle with the first coordinate
axis, increasing from $0$ to $\pi/2$.
Write
$\Delta\theta_{k,i}=\theta_i(t_{k+1})-\theta_i(t_k)$.
Since $w_i(t)$ is linear in $t$ and $a_i(t)=\frac{w_i(t)^\top}{\|w_i(t)\|_2^2}\frac{d w_i(t)}{dt}$,
\begin{equation}
\begin{aligned}
1+h\,a_i(t_k)
&=
\frac{w_i(t_k)^\top w_i(t_{k+1})}
{\|w_i(t_k)\|_2^2}\\
&=
\frac{\|w_i(t_{k+1})\|_2}{\|w_i(t_k)\|_2}
\cos\Delta\theta_{k,i}.
\end{aligned}
\label{eq:supp_euler_factor}
\end{equation}
Multiplying over all steps telescopes the norm ratios, yielding
\begin{equation}
\widehat n_{S,i}
=
\frac{q_{i,S}}{\rho_i}n_{0,i},
\qquad
q_{i,S}
=
\prod_{k=0}^{S-1}\cos\Delta\theta_{k,i}.
\label{eq:supp_euler_endpoint}
\end{equation}
Since each angle increment $\Delta\theta_{k,i}$ lies in $[0,\pi/2]$, we have $0\leq q_{i,S}\leq1$.
The resulting noise vector $\widehat n_S$ has independent zero-mean Gaussian 
coordinates with standard deviations $\sigma_{1,i}q_{i,S}$.
We denote its distribution by $\widehat p_{1,S}$.

Using $1-\prod_k u_k\leq\sum_k(1-u_k)$ for
$u_k\in[0,1]$, $1-\cos z\leq z^2/2$, and
Cauchy--Schwarz on each time interval, we obtain
\begin{equation}
\begin{aligned}
1-q_{i,S}
&\leq
\sum_{k=0}^{S-1}
\left(1-\cos\Delta\theta_{k,i}\right)\\
&\leq
\frac{1}{2}\sum_{k=0}^{S-1}
(\Delta\theta_{k,i})^2\\
&\leq
\frac{1}{2S}
\int_0^1
\left(\frac{d\theta_i(t)}{dt}\right)^2\,dt,
\end{aligned}
\label{eq:supp_angle_error_bound}
\end{equation}
where $\frac{d\theta_i(t)}{dt}=\rho_i/[\rho_i^2(1-t)^2+t^2]$.
Changing variables to $\theta=\theta_i(t)$, with
$t=\rho_i\sin\theta/(\cos\theta+\rho_i\sin\theta)$,
gives
\begin{equation}
\begin{aligned}
&\int_0^1
\left(\frac{d\theta_i(t)}{dt}\right)^2\,dt\\
&\quad=
\frac{1}{\rho_i}
\int_0^{\pi/2}
(\cos\theta+\rho_i\sin\theta)^2\,d\theta\\
&\quad=
1+\frac{\pi}{4}\left(\rho_i+\rho_i^{-1}\right).
\end{aligned}
\label{eq:supp_angle_integral}
\end{equation}

For the two zero-mean diagonal Gaussian distributions considered here,
the squared 2-Wasserstein distance equals the sum of squared
differences between corresponding standard deviations.
Combining~\eqref{eq:supp_angle_error_bound} and~\eqref{eq:supp_angle_integral},
we have
\begin{equation}
\begin{aligned}
&W_2^2\!\left(
\widehat p_{1,S},\mathcal{N}(0,\Sigma_1)
\right)\\
&\quad=
\sum_{i=1}^{d}\sigma_{1,i}^2(1-q_{i,S})^2\\
&\quad\leq
\frac{\operatorname{tr}(\Sigma_1)}{4S^2}
\left[
1+\frac{\pi}{4}
\max_i(\rho_i+\rho_i^{-1})
\right]^2.
\end{aligned}
\label{eq:supp_sampling_error_bound}
\end{equation}
Taking square roots and dividing by
$\sqrt{\operatorname{tr}(\Sigma_1)}$ gives the stated bound.
Finally, $\rho_i+\rho_i^{-1}\geq2$, with equality
if and only if $\rho_i=1$.
For fixed $\Sigma_1$ and $S$, this upper bound is
therefore minimized if and only if
$\Sigma_0=\Sigma_1$.
\end{proof}

\section{Details of the Physics-Based Noise Prior}
\label{sec:supp_pg}

\paragraph{Parameter calibration.}
We calibrated the PG prior using $K=5$ clean--noisy RAW pairs per ISO 
from the training set.
Given a paired observation $(x_{\mathrm{clean}},x_{\mathrm{noisy}})$, we 
rescaled the noisy image to the clean exposure level and computed
\begin{equation}
s=x_{\mathrm{clean}},
\qquad
e=r x_{\mathrm{noisy}}-x_{\mathrm{clean}}=n_1,
\end{equation}
where $r$ denotes the exposure ratio.
Under the PG model, noise variance depends linearly on clean 
intensity~\cite{foi2008practical}:
\begin{equation}
\operatorname{Var}(e\mid s)=\alpha s+\beta,
\label{eq:supp_pg_variance}
\end{equation}
where $\alpha>0$ is the signal-dependent noise coefficient and
$\beta\geq0$ is the Gaussian signal-independent noise parameter.
Both coefficients are fitted per ISO at the exposure level of the clean reference.

We divided the $K$ clean--noisy pairs into $3\times3$ patches
and computed the mean clean intensity and noise residual variance 
within each patch.
We then grouped patches by their mean clean intensity into discrete
bins and estimated $\alpha$ and $\beta$ by fitting 
\Cref{eq:supp_pg_variance} to the binned statistics.

\paragraph{Prior sampling.}
Given a clean RAW image $x_{\mathrm{clean}}$ and the calibrated 
parameters $(\hat{\alpha},\hat{\beta})$, we independently draw Poisson and Gaussian 
random variables:
\begin{equation}
k\sim\operatorname{Poisson}
\left(\frac{x_{\mathrm{clean}}}{\hat{\alpha}}\right),
\qquad
\epsilon\sim\mathcal{N}(0,\hat{\beta}),
\end{equation}
where sampling is performed element-wise.
The physics-based noise sample is
\begin{equation}
n_0=\hat{\alpha}k-x_{\mathrm{clean}}+\epsilon,
\label{eq:supp_pg_sampling}
\end{equation}
where $\hat{\alpha}k-x_{\mathrm{clean}}$ and $\epsilon$
represent signal-dependent shot noise and signal-independent
read noise, respectively.
The resulting noise $n_0$ initializes RAPID's learned
transport dynamics at $t=0$.

\section{Additional Experimental Details}
\label{sec:supp_setup}

\paragraph{Data preprocessing.}
We normalized RAW images by subtracting the black level and dividing by the pixel
value range between the white and black levels.
The black and white levels were 512 and 16,383 for the Sony A7S II data in SID and 
ELD, and 64 and 1,023 for LRID.
We packed each Bayer image into four channels according to its color filter pattern.
The resulting spatial resolutions were $1424\times2128$ for SID and ELD, 
and $1736\times2312$ for LRID.
Noisy observations were rescaled to the corresponding clean exposure level before
noise extraction.
Synthetic noisy inputs were formed by adding the generated noise to the normalized 
clean RAW images at the clean exposure level.

\paragraph{Dark shading correction and shot noise augmentation.}
Following NoiseDiff~\cite{lu2025dark}, we used dark shading correction (DSC) and shot
noise augmentation (SNA)~\cite{feng2023learnability} for the RAPID$^*$
configuration on SID and ELD.
Specifically, DSC subtracts a spatially varying dark-shading map calibrated from additional
dark frames.
Let $y$ denote the normalized, exposure-aligned noisy input and $d$ the 
corresponding calibration map expressed at the same scale.
The correction is $y_{\mathrm{DSC}}=y-d$.
The corresponding correction was applied during both denoiser training and evaluation.

During training, SNA augments clean intensities and adds additional Poisson
noise to the noisy inputs.
For a clean patch $x$, we sample non-negative channel-wise augmentation factors
$a$ and construct augmented clean data $x'$ and noisy patch $y'$:
\begin{equation}
\begin{aligned}
\Delta x &= a\odot x, \\
z &\sim \operatorname{Poisson}(\Delta x/\gamma), \\
x' &= x+\Delta x, \\
y' &= y_{\mathrm{DSC}}+\gamma z,
\end{aligned}
\end{equation}
where $\odot$ denotes element-wise multiplication and $\gamma$ is the effective
shot-noise coefficient at the normalized, exposure-aligned scale.
Poisson sampling is performed element-wise.
This increases intensity and color diversity while adding shot noise consistent
with the signal increment.

\paragraph{Initial training pools.}
We constructed the initial synthetic training pools by extracting $512\times512$ 
patches from packed clean RAW images with a stride of 384 pixels.
Additional patches were aligned with the bottom and right image boundaries to 
cover the full image, yielding 24 patches per SID image and 30 patches per LRID image.
For SID, we used 10 clean images for each of the 62 ISO--ratio settings, 
producing $62\times10\times24=14{,}880$ synthetic patch pairs.
For LRID, we used one clean reference for each of the 474 scene--gain combinations, 
producing $474\times30=14{,}220$ synthetic patch pairs.
During pseudo-online training, the data engine randomly selected clean RAW images from
the training split, cropped patches at random locations, and synthesized new noise 
realizations.

\paragraph{Offline training configuration.}
For the offline training ablation, we used RAPID to generate a fixed synthetic training 
pool following the data preparation protocol of NoiseDiff~\cite{lu2025dark}.
We first generated 24 synthetic patch pairs for each of the 1,865 pairs in the SID 
training list.
For ISO--ratio settings with fewer than 20 pairs, additional clean images were sampled 
to bring the number of image instances to 30 per setting.
This added 705 image instances across 32 settings, yielding $(1{,}865+705)\times24=61{,}680$
synthetic patch pairs.
The pool remained fixed throughout denoiser training.
Following the NoiseDiff denoiser training configuration~\cite{lu2025dark}, we trained this ablation
variant for 500 epochs with a batch size of 4, using random $256\times256$ crops 
from the pre-generated $512\times512$ patch pairs.

\paragraph{Cross-sensor fine-tuning.}
We adapted the noise generator pretrained on the full SID training set to LRID 
through two-stage fine-tuning.
During the first five epochs, we optimized only the conditioning embedding 
parameters with a learning rate of $10^{-4}$, while keeping the remaining 
network parameters frozen.
For the following 195 epochs, we jointly optimized all parameters, using a 
learning rate of $10^{-4}$ for the embeddings and $5\times10^{-5}$ for the 
remaining network.
Both stages used the same 55 selected LRID training pairs.

\paragraph{Noise distribution metrics.}
We evaluated noise synthesis fidelity using symmetric KL divergence and the 1D 
Wasserstein distance $W_1$ between real and synthetic noise distributions.
Real noise was obtained by subtracting the clean reference from the 
exposure-aligned noisy observation.

We constructed histograms using 256 uniformly spaced bins over $[-1,1]$.
Histogram counts were divided by the total number of noise samples in the 
corresponding channel.
Let $p_b$ and $q_b$ denote the probabilities of real and synthetic noise in 
bin $b$, respectively.
Bins with zero frequency in either histogram were excluded.
The symmetric KL estimate was computed as
\begin{equation}
\widehat{D}_{\mathrm{SKL}}
=
\frac{1}{2}
\sum_{\substack{b:\,p_b>0\\q_b>0}}
\left(
p_b\log\frac{p_b}{q_b}
+
q_b\log\frac{q_b}{p_b}
\right).
\end{equation}
We computed $W_1$ directly from the real and synthetic noise samples using existing function
\texttt{scipy.stats.wasserstein\_distance}.
Both metrics were computed separately for each packed RAW
channel and averaged across the four channels and test pairs.

\section{Additional Results}
\label{sec:supp_results}

\subsection{Noise Synthesis Fidelity and Statistics}
\label{subsec:supp_noise}

\begin{table}[h]
\centering
\setlength{\tabcolsep}{4pt}
\renewcommand{\arraystretch}{1}
\caption{Noise synthesis fidelity on SID.
Each column pair reports symmetric KL divergence ($\times10^{2}$)
and $W_1$ ($\times10^{3}$); lower is better.
Gaussian-source FM and RAPID both use 20 NFE.
The best values are highlighted in \textcolor{blue}{blue}.}
\resizebox{\linewidth}{!}{%
    \begin{tabular}{l|cc|cc|cc|cc}
    \hline
    Method
    & \multicolumn{2}{c|}{$\times100$}
    & \multicolumn{2}{c|}{$\times250$}
    & \multicolumn{2}{c|}{$\times300$}
    & \multicolumn{2}{c}{Overall} \\
    \Xhline{2.5\arrayrulewidth}

    PG
    & 17.61 & 12.41
    & 36.69 & 32.99
    & 48.00 & 34.28
    & 35.95 & 27.59 \\


    2-shots
    & 4.54 & 4.29
    & \first{5.34} & 8.02
    & \first{8.07} & 9.87
    & 6.26 & 7.72 \\

    NoiseDiff
    & \first{1.94} & 2.91
    & 5.59 & 5.20
    & 9.45 & 7.00
    & \first{6.17} & 5.30 \\

    Gaussian FM
    & 35.78 & 7.66
    & 27.17 & 8.69
    & 32.20 & 9.97
    & 31.78 & 8.93 \\

    RAPID
    & 2.06 & \first{2.80}
    & 5.84 & \first{5.06}
    & 10.02 & \first{6.64}
    & 6.51 & \first{5.08} \\

    \hline
    \end{tabular}%
}
\label{tab:supp_noise_fidelity}
\end{table}

\begin{figure*}[t]
    \centering
    \begin{overpic}[width=\linewidth]{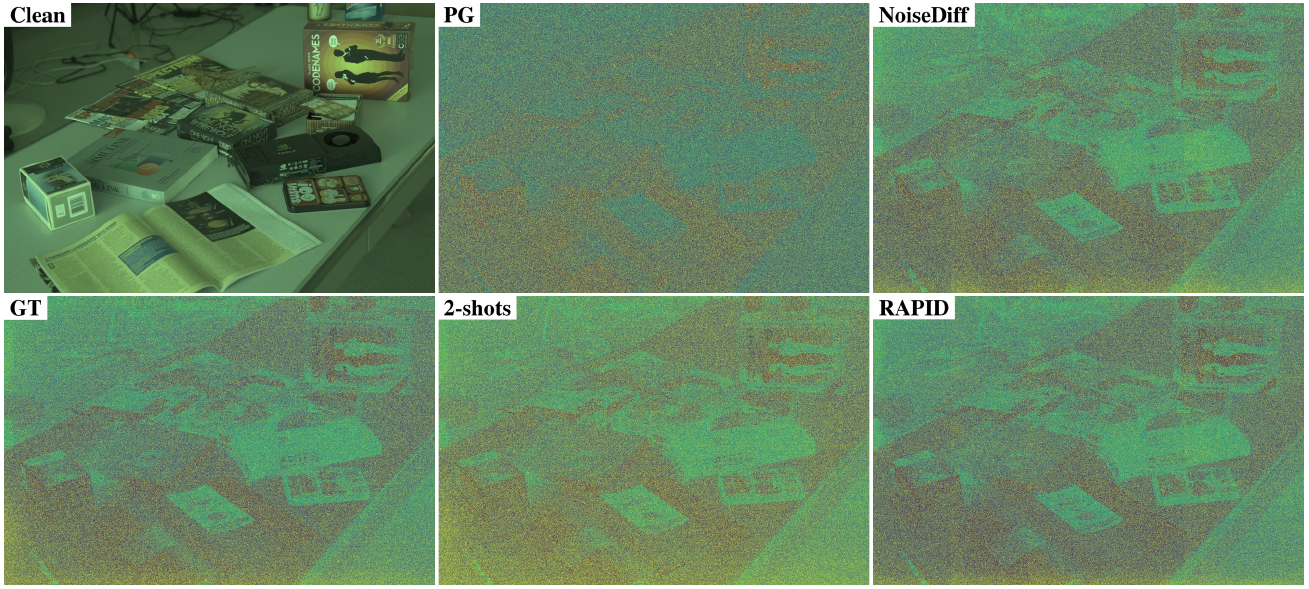}
    \end{overpic}
    \caption{\textbf{Real and synthesized noise maps.}
    Noise generated by PG, 2-shots, NoiseDiff, and RAPID is compared with real noise 
    extracted from the paired RAW observations.
    All noise maps use the same visualization scale.
    }
    \label{fig:supp_noise_map}
\end{figure*}

\begin{figure*}[t]
    \centering
    \begin{overpic}[width=\linewidth]{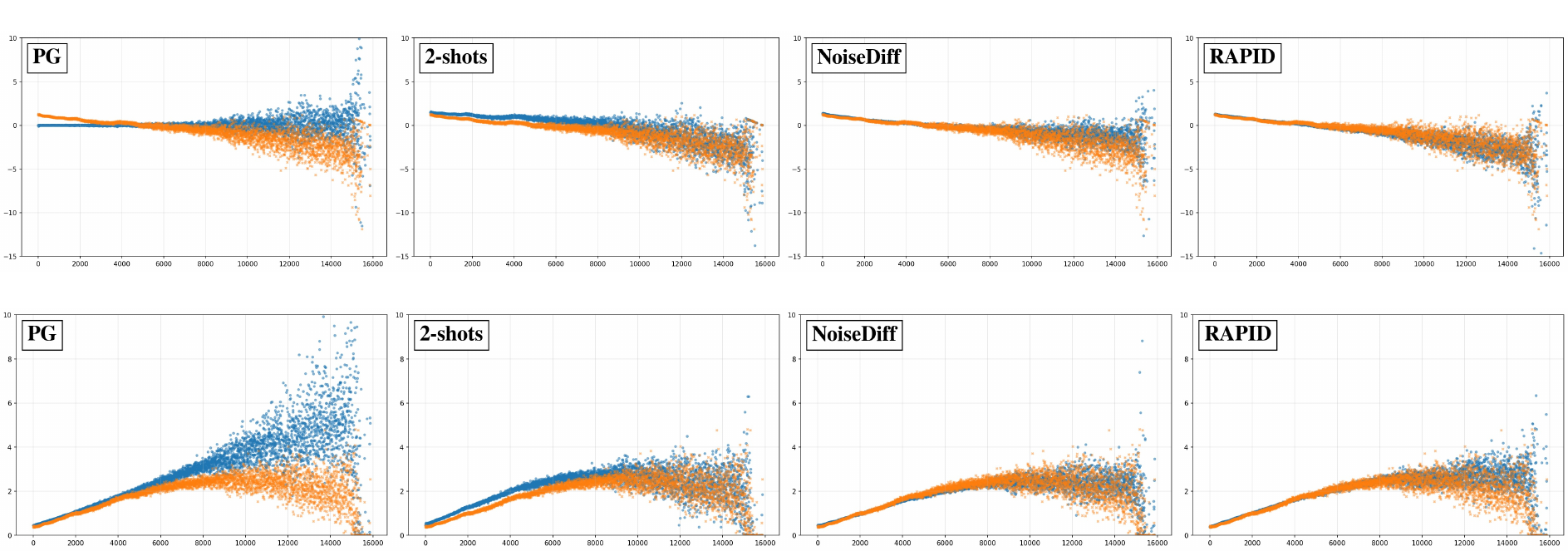}
    \put(1,33.5){\textbf{A. Intensity vs mean}}
    \put(1,16.2){\textbf{B. Intensity vs variance}}
    \end{overpic}
    \caption{\textbf{Noise statistics versus clean intensity.}
    Normalized clean intensities were multiplied by 15,871 and rounded to integer 
    DN bins.
    Each point reports the noise mean or variance over pixel locations within the 
    corresponding intensity bin.
    The top and bottom rows show noise mean and variance in units of $10^3$ DN 
    and $10^7$ DN$^2$, respectively.
    \textcolor{orange}{Orange} and \textcolor{blue}{blue} points denote real and 
    synthesized noise, respectively.}
    \label{fig:supp_noise_stats}
\end{figure*}

\begin{figure*}[t]
    \centering
    \begin{overpic}[width=0.8\linewidth]{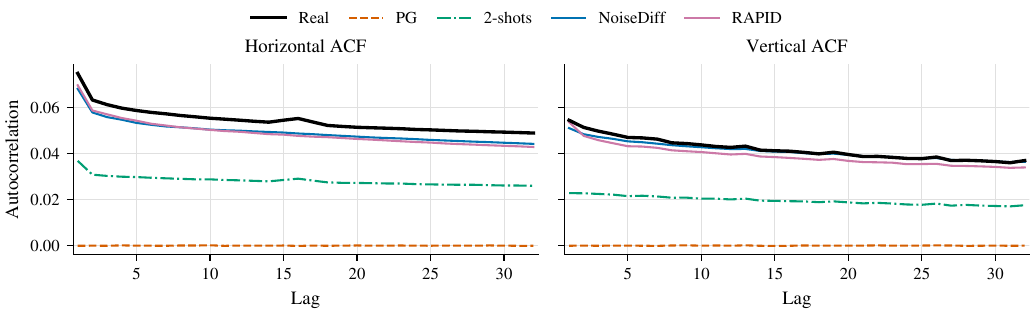}
    \end{overpic}
    \caption{\textbf{Spatial noise correlations on SID.}
    Horizontal and vertical autocorrelation functions (ACFs) were 
    averaged across the four packed RAW channels and test images.
    Lags denote spatial offsets in packed pixels.}
    \label{fig:supp_acf}
\end{figure*}

\begin{figure*}[!t]
    \centering
    \begin{overpic}[width=0.7\linewidth]{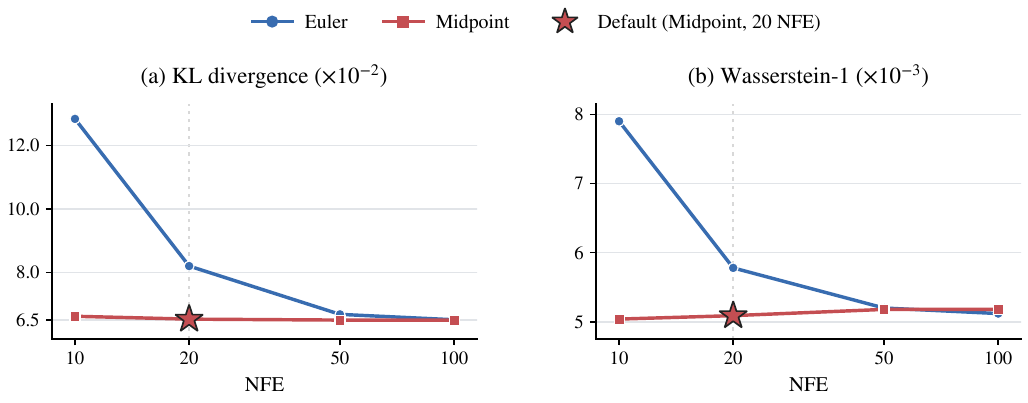}
    \end{overpic}
    \caption{\textbf{Effect of sampling solver and budget on the SID dataset.}
    Lower KL divergence and $W_1$ indicate better synthesis fidelity.
    The star marks our default configuration:
    10 explicit midpoint steps, corresponding to 20 NFE.}   
    \label{fig:supp_solver}
\end{figure*}

\paragraph{Quantitative fidelity.}
\Cref{tab:supp_noise_fidelity} provides a quantitative comparison of noise synthesis 
fidelity and includes a Gaussian-source variant of RAPID to evaluate the effect of 
physics initialization.
We evaluated 45 SID test pairs by randomly selecting one pair per ISO--ratio setting.
RAPID achieves the lowest $W_1$ across all exposure ratios, while NoiseDiff 
and 2-shots obtain lower KL divergence in different settings.
Both RAPID and its Gaussian-source variant used 
the explicit midpoint solver with 10 steps, corresponding to 20 NFE.
Physics initialization reduces overall KL divergence from $31.78\times10^{-2}$ to 
$6.51\times10^{-2}$ and $W_1$ from $8.93\times10^{-3}$ to $5.08\times10^{-3}$,
with improvements across all three exposure ratios.
These results support the importance of physics initialization for accurate noise 
synthesis under the few-step sampling configuration.

\paragraph{Noise maps.}
\Cref{fig:supp_noise_map} compares real noise with samples synthesized by selected representative
baselines, including PG, 2-shots, and NoiseDiff, alongside RAPID.
%
%
PG shows visible differences from real noise, while 2-shots exhibits an overall intensity shift.
NoiseDiff and RAPID more closely reproduce the intensity variations and noise texture, 
with RAPID providing substantially faster sampling.

\paragraph{Intensity-dependent statistics.}
\Cref{fig:supp_noise_stats} further compares the statistical relationship between clean 
intensity and noise mean and variance.
PG fails to capture the nonzero noise mean and overestimates the variance at higher intensities.
2-shots better approximates these trends but retains a mean offset and overestimates variance 
over part of the intensity range.
NoiseDiff and RAPID follow the real noise statistics more closely.
In particular, RAPID corrects the mean and variance discrepancies of the PG prior, 
demonstrating the benefit of learned transport beyond the initial physical approximation.

\paragraph{Spatial correlations.}
\Cref{fig:supp_acf} compares the horizontal and vertical autocorrelation functions 
(ACFs)~\cite{liu2008automatic}, which measure the correlation between noise values at
different spatial offsets.
We computed ACFs separately for each packed RAW channel by subtracting its spatial mean 
and normalizing the estimated autocovariance by its spatial variance.
Let $\tilde{n}_{y,x}=n_{y,x}-\bar{n}$ denote the centered noise and $\sigma_n^2$ its
spatial variance.
We estimated the spatially averaged normalized horizontal autocorrelation at lag $d$ as
\begin{equation}
A_{\mathrm{h}}(d)
=
\frac{
\sum_{y=1}^{H}\sum_{x=1}^{W-d}
\tilde{n}_{y,x}\tilde{n}_{y,x+d}
}{
H(W-d)\sigma_n^2
},
\end{equation}
where $H$ and $W$ are the height and width of the packed RAW channel.
Vertical autocorrelation was computed analogously using pixel pairs separated along the vertical direction.
We evaluated lags from 1 to 32 packed pixels using only valid overlapping regions 
and averaged the resulting curves across the four channels and the same 45 test pairs.

PG exhibits near-zero autocorrelation at nonzero lags, failing to reproduce the 
spatial correlations present in real noise.
2-shots captures some spatial correlation but underestimates its magnitude.
NoiseDiff and RAPID produce results which are close to the real autocorrelation profiles.
These results show that RAPID captures spatial correlations not represented by the 
PG model, achieving profiles similar to NoiseDiff with substantially faster sampling.

\subsection{Effect of Sampling Solver and Budget}
\label{subsec:supp_solver}

\Cref{fig:supp_solver} compares Euler and midpoint sampling solvers under different 
numbers of network function evaluations (NFE).
At low sampling budgets, midpoint achieves lower KL divergence and $W_1$ than Euler
at the same NFE.
Increasing the midpoint sampling budget beyond 20 NFE provides little improvement 
in KL divergence and no consistent improvement in $W_1$.
These results support our default choice of 10 midpoint steps (20 NFE) for efficient
noise synthesis.

\subsection{Qualitative Denoising Comparisons}
\label{subsec:supp_denoising}
\begin{figure*}[t]
    \centering
    \begin{overpic}[width=0.9\linewidth]{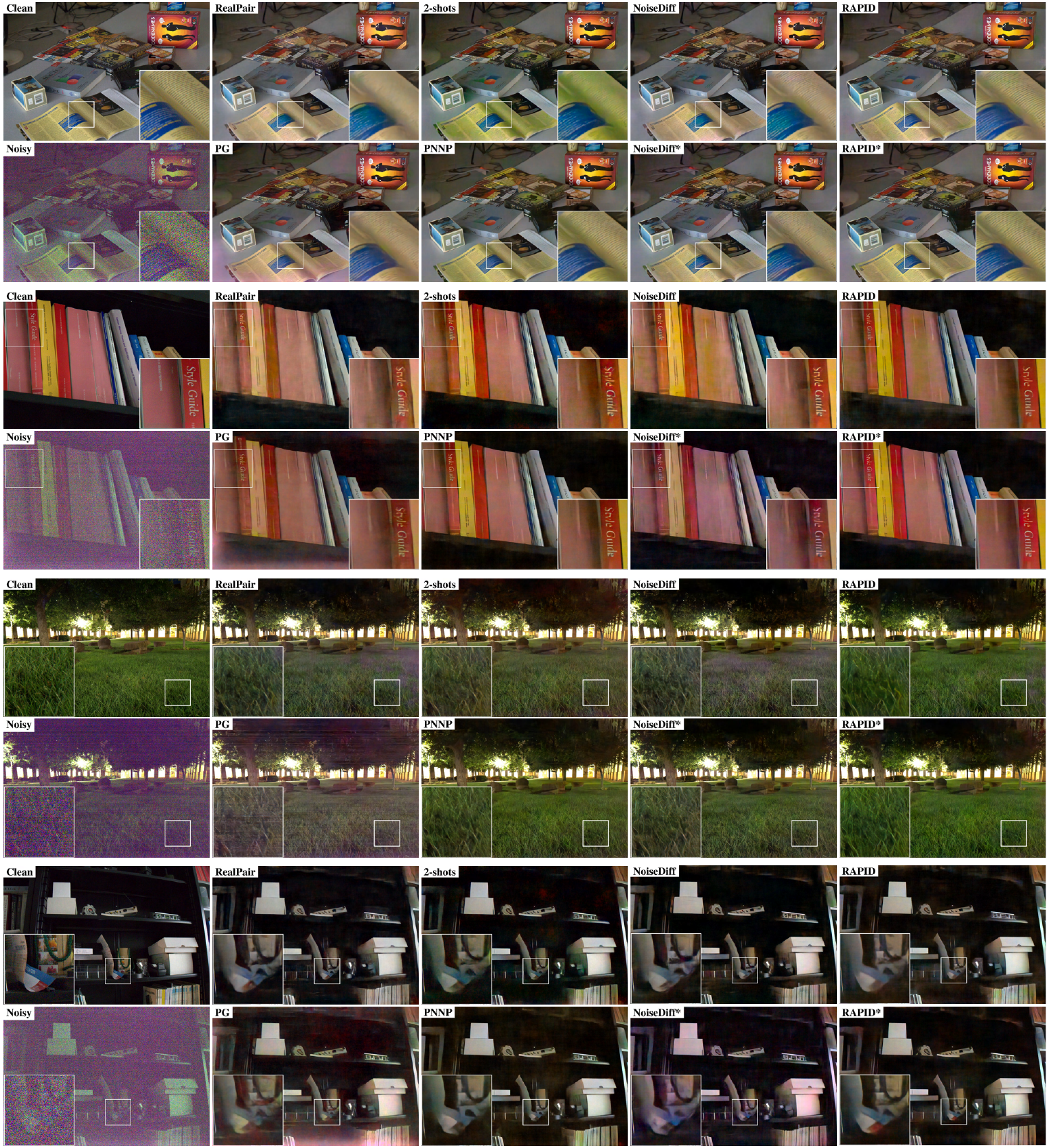}
    \end{overpic}
    \caption{\textbf{Additional qualitative comparisons on SID.}
    The first two examples use an exposure ratio of $\times250$, and the last two use 
    $\times300$.
    Superscript $*$ denotes use of DSC and SNA.
    Zoom in for details.}
    \label{fig:supp_sid}
\end{figure*}

\begin{figure*}[t]
    \centering
    \begin{overpic}[width=0.9\linewidth]{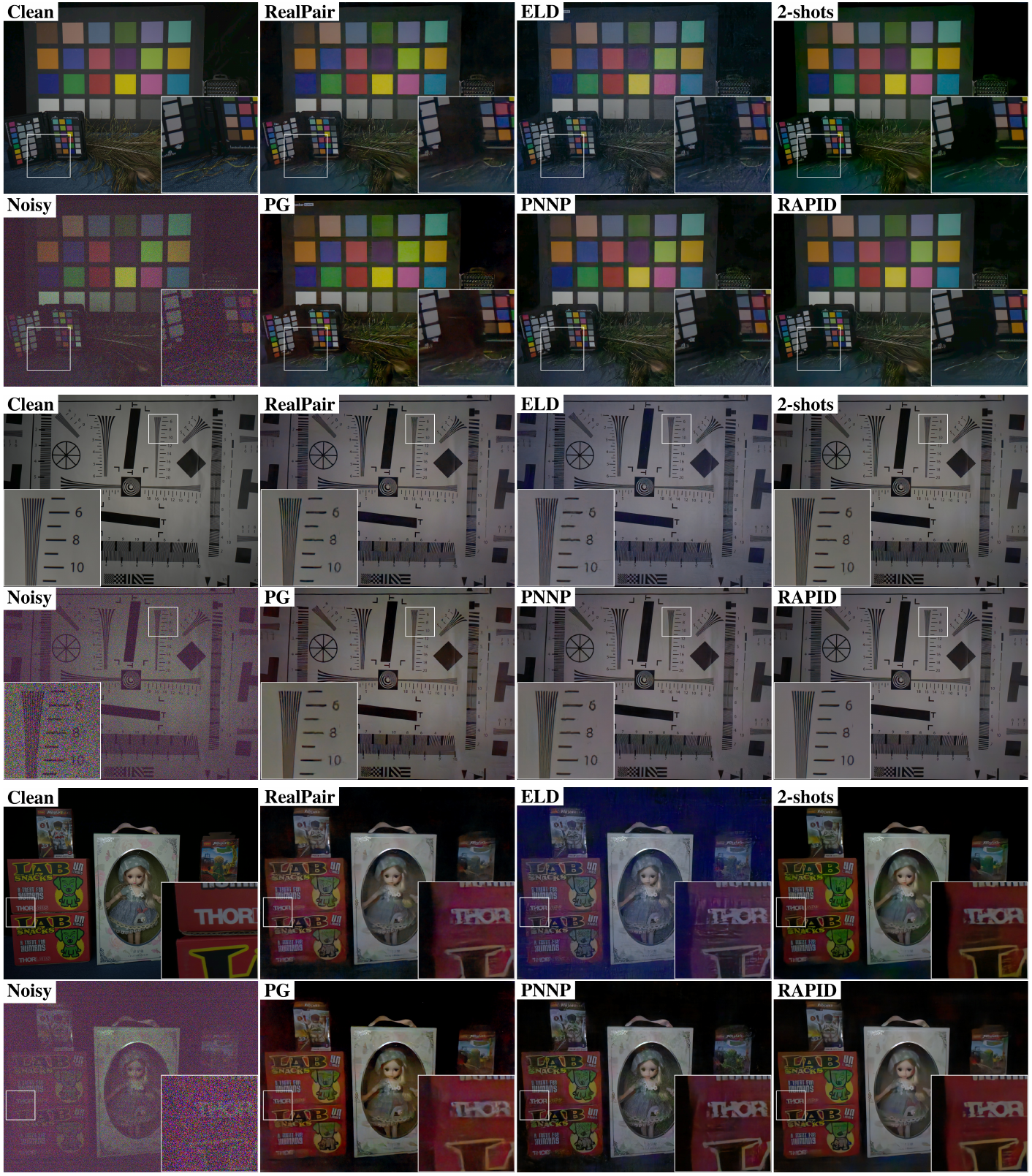}
    \end{overpic}
    \caption{\textbf{Additional qualitative comparisons on LRID.}
    The three examples use digital gain $\times4$ (exposure ratio $\times256$), digital 
    gain $\times8$ (exposure ratio $\times512$), and digital gain 
    $\times16$ (exposure ratio $\times1024$), respectively.
    Zoom in for details.}
    \label{fig:supp_lrid}
\end{figure*}

\paragraph{Comparison with baselines.}
\Cref{fig:supp_sid,fig:supp_lrid} provide additional comparisons with selected baselines on 
SID~\cite{chen2018learning} and LRID~\cite{feng2023learnability}.
RAPID preserves colors and local details across these examples, including text, 
textured surfaces, and fine structures.
For visualization, all outputs were processed using the same ISP pipeline, with the same 
brightness adjustment applied across methods within each example.

\begin{figure*}[t]
    \centering
    \begin{overpic}[width=0.87\linewidth]{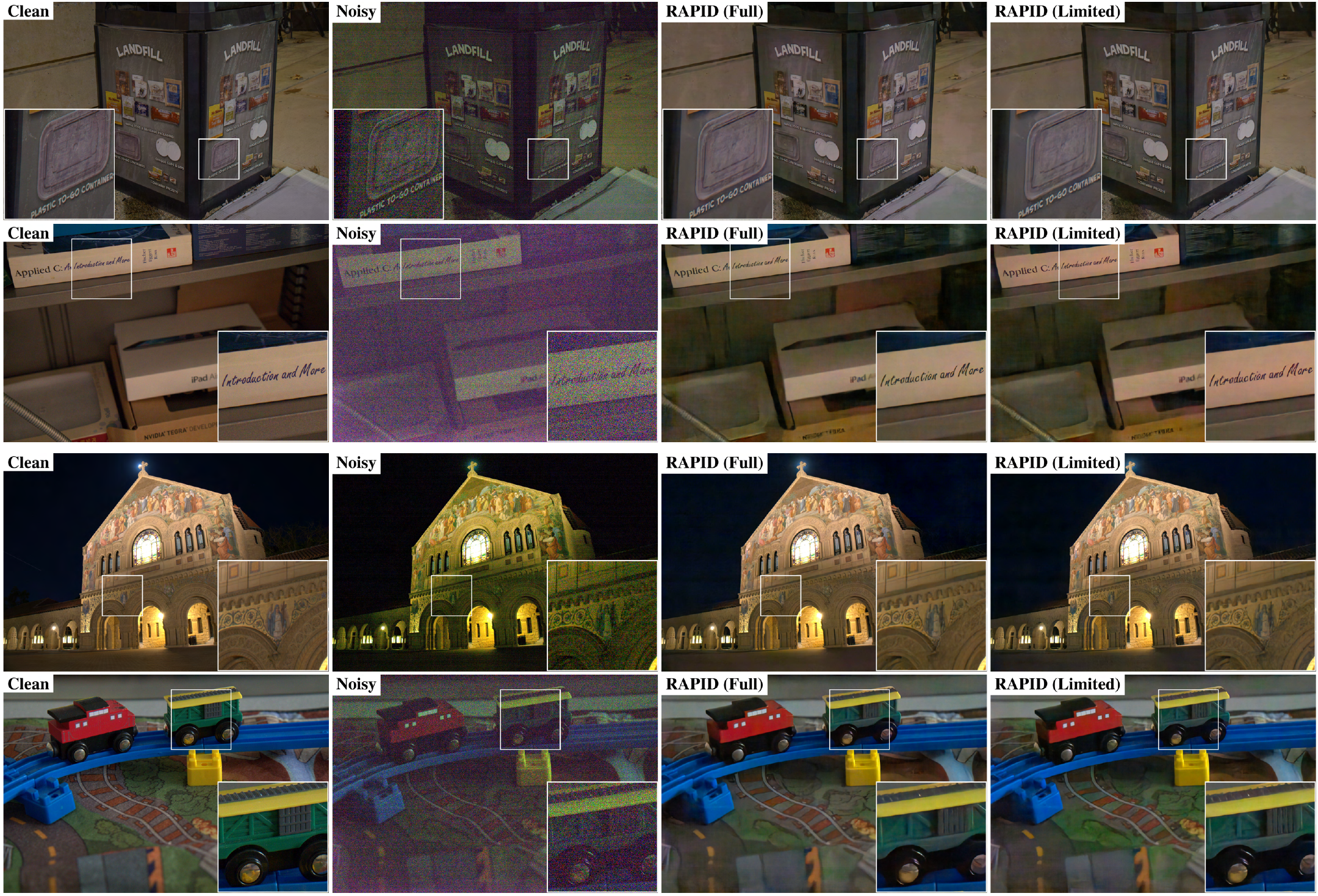}
    \end{overpic}
    \caption{\textbf{Limited-data training on SID.}
    Full and Limited denote noise generators trained on 1,865 and 310 real pairs, 
    respectively.
    The first two rows use exposure ratio $\times250$, and the last two use 
    $\times300$.
    Zoom in for details.}
    \label{fig:supp_sid_fewshot}
\end{figure*}

\begin{figure*}[h]
    \centering
    \begin{overpic}[width=0.87\linewidth]{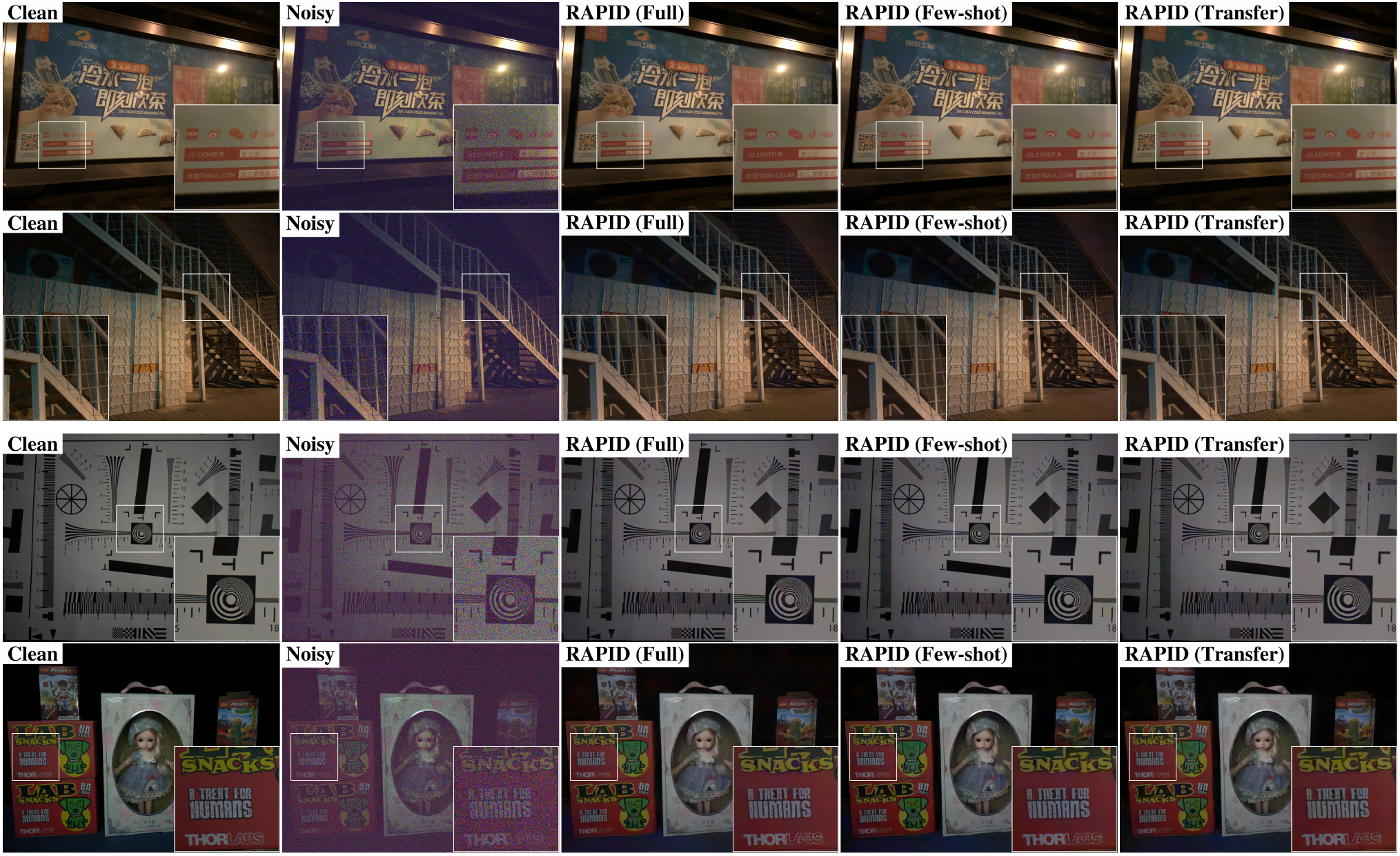}
    \end{overpic}
    \caption{\textbf{Few-shot cross-sensor adaptation on LRID.}
    Full uses all LRID training pairs.
    Few-shot and Transfer use the same 55 pairs for training from scratch and 
    fine-tuning from SID-pretrained weights, respectively.
    The first two rows use digital gain $\times4$ (exposure ratio $\times256$), 
    and the last two use digital gain $\times16$ (exposure ratio $\times1024$).
    Zoom in for details.}
    \label{fig:supp_lrid_fewshot}
\end{figure*}

\paragraph{Limited-data training and cross-sensor adaptation.}
\Cref{fig:supp_sid_fewshot} compares denoising results obtained using RAPID noise generators 
trained on the full 1,865-pair training set and the 310-pair subset.
Despite the reduction in training data, the limited-data model largely preserves the colors
and structures recovered by the full-data model.
\Cref{fig:supp_lrid_fewshot} compares full-data training, few-shot training from scratch, 
and cross-sensor fine-tuning on LRID.
Using the same 55 target-sensor pairs, both few-shot training and cross-sensor 
fine-tuning produce results visually close to full-data training, with fine-tuning 
providing slightly better recovery of text and fine structures.

\section{Noise Characteristics across Datasets}
\label{sec:supp_dataset_analysis}
During our experiments, we noticed that the relative denoising performance of different
methods varies across datasets.
For example, PNNP~\cite{feng2026learning} performs strongly on SID but is less competitive on LRID, whereas 
2-shots and RAPID remain competitive on both datasets.
To explore possible contributing factors, we analyzed paired-observation consistency 
and spatial noise structure in the SID and LRID training splits.

\subsection{Consistency of paired observations.}
Feng et al.~\cite{feng2023learnability} identify spatial and intensity misalignment in 
SID as its limitations.
We assessed photometric consistency between exposure-aligned noisy observations and 
their clean references.
For each acquisition setting, we averaged two repeated noisy observations and computed 
$16\times16$ block means separately for each packed RAW channel.
We estimated a global translation using phase correlation and compensated for it when 
aligning the block means.
We then fitted their intensity relationship using Huber regression:
\begin{equation}
    \bar{y}_j \approx a x_j+b,
\end{equation}
where $x_j$ and $\bar{y}_j$ denote the corresponding clean and averaged noisy block 
intensities, respectively.
We excluded saturated or invalid blocks and restricted clean intensities to $[0.005,0.9]$.
The gain $a$ and offset $b$ describe multiplicative and additive photometric 
discrepancies, with ideal values corresponding to $a=1$ and $b=0$.

We compared the discrepancies using $|a-1|$ and $|b|$, averaging within each scene and 
then across scenes.
The mean gain deviation was 5.31\% on SID and 2.31\% on LRID, while the mean absolute 
offset was 0.0165 and 0.00245, respectively, in normalized RAW units.
These results indicate smaller photometric discrepancies in the evaluated LRID pairs, 
consistent with the concerns about SID raised in~\cite{feng2023learnability}.

Smaller discrepancies may reduce the brightness-mismatch effect in the extracted noise
residuals, providing more reliable supervision for learning-based noise models
such as RAPID.
Physics-based noise models calibrated or learned from dark frames, such as PNNP and ELD, 
do not directly benefit from this improvement in paired noise supervision.
This difference may partly explain RAPID's larger denoising gains over PNNP on LRID.

\begin{table}[t]
\centering
\setlength{\tabcolsep}{4pt}
\renewcommand{\arraystretch}{1}
\caption{Spatial autocorrelation of real noise in the SID
and LRID training splits.
Values report $10^3\times\mathrm{ACF}$, averaged across
packed RAW channels and 156 and 124 scenes, respectively.
Lags are measured in packed RAW pixels.}
\begin{tabular}{ll|ccc}
\hline
\multirow{2}{*}{Dataset}
& \multirow{2}{*}{Direction}
& \multirow{2}{*}{Lag 1}
& \multicolumn{2}{c}{Mean ACF} \\
& & & Lags 2--8 & Lags 9--32 \\
\hline
\multirow{2}{*}{SID}
& Horizontal & 37.367 & 21.321 & 20.993 \\
& Vertical   &  2.168 &  0.989 &  0.341 \\
\hline
\multirow{2}{*}{LRID}
& Horizontal & 66.955 &  1.541 &  1.307 \\
& Vertical   & 53.845 &  0.009 & -0.024 \\
\hline
\end{tabular}
\label{tab:supp_dataset_acf}
\end{table}

\subsection{Spatial noise structure.}
The Sony subset of SID and LRID were captured using a Sony A7S II camera and a Redmi K30 
smartphone with a Sony IMX686 sensor, respectively.
We compared their spatial noise structures using repeated captures acquired under 
the same setting within each dataset's training split.
Specifically, we first computed the difference between two exposure-aligned noisy observations.
For each packed RAW channel, let $d_{y,x}$ denote this difference and $\tilde{d}_{y,x}=d_{y,x}-\bar{d}$ its mean-centered value.
We computed the horizontal ACF at lag $\ell$ as
\begin{equation}
A_{\mathrm{h}}(\ell)
=
\frac{
\sum_{y=1}^{H}\sum_{x=1}^{W-\ell}
\tilde{d}_{y,x}\tilde{d}_{y,x+\ell}
}{
H(W-\ell)\sigma_d^2
},
\end{equation}
where $H$ and $W$ denote the spatial dimensions of the evaluated region, and
$\sigma_d^2=\frac{1}{HW}\sum_{y,x}\tilde{d}_{y,x}^{\,2}$ is its spatial variance.
The vertical ACF was computed analogously using vertically separated pixel pairs.
We evaluated lags from 1 to 32 packed RAW pixels and aggregated the results within each 
training scene, including across channels, before averaging equally across scenes.

As shown in~\Cref{tab:supp_dataset_acf}, SID exhibits
persistent horizontal correlations.
In contrast, LRID shows stronger nearest-neighbor
correlations in both directions, followed by much lower
mean correlations over lags 2--8 and 9--32.
These observations indicate distinct spatial structures
in the temporally varying noise of the two datasets.

Notably, the persistent horizontal correlations observed on SID are compatible with 
PNNP's band-wise noise model, which samples random offsets from calibrated 
distributions and shares each offset across a row or column~\cite{feng2026learning}.
However, these components do not directly capture the nearest-neighbor correlations 
observed on LRID, and its pixel-wise proxy component does not explicitly model 
dependencies between neighboring pixels.
This mismatch may contribute to PNNP's weaker relative denoising performance on LRID.
In comparison, 2-shots~\cite{lu20262} augments measured dark frames and can retain 
spatial structure present in these measurements.
RAPID learns a spatial U-Net velocity field through flow matching dynamics, allowing it 
to capture fine-grained noise dependencies beyond those represented by its PG prior.
Together, paired-data consistency and differences in spatial noise structure offer 
possible explanations for the observed performance variation across datasets.

\clearpage
\twocolumn
\raggedbottom

{
    \small
    \bibliographystyle{ieeenat_fullname}
    \bibliography{main}
}